\documentclass[12pt]{article}

\usepackage[letterpaper,margin=1in,footskip=0.25in]{geometry}
\usepackage{setspace}
\usepackage[T1]{fontenc}
\usepackage{newtxtext}

\usepackage{amsmath,amsfonts,amssymb,amsthm,amsxtra,amstext,enumitem}
\usepackage{newtxmath}
\usepackage{bbm}
\usepackage{accents}

\usepackage{graphicx}
\usepackage{subcaption}
\usepackage{tikz}
\usepackage{pgfplots}
\usepackage{multicol}
\usepackage{sgame}

\usepackage{comment}
\usepackage{xcolor}
\definecolor{nberblue}{RGB}{0,90,155}

\usepackage[authoryear,round]{natbib}
\usepackage[
    colorlinks=true,
    linkcolor=nberblue,
    citecolor=nberblue,
    urlcolor=nberblue
]{hyperref}

\newtheorem{prop}{Proposition}
\newtheorem{lemma}{Lemma}

\newtheorem{corollary}{Corollary}

\begin{document}

\onehalfspacing

\title{Strategic Trial and Error in Innovation 
}

\date{\today}

\author{\hspace{2mm} Fei Li\footnote{University of North Carolina at Chapel Hill, \texttt{lifei@email.unc.edu}.} \qquad Mofei Zhao\footnote{School of Economics and Management, Beihang University, \texttt{zhaomf@buaa.edu.cn}.} \qquad Wu Zhu\footnote{School of Economics and Management, Tsinghua University, \texttt{zhuwu@sem.tsinghua.edu.cn}.}}

\maketitle

\begin{abstract}
Firms sequentially experiment with related technological approaches. A firm may choose an expensive approach to make imitation costly, inducing future competitors to pursue cheaper alternatives with a greater risk of failure. This strategic incentive shapes innovation dynamics and policy outcomes. Experimentation can begin with small investment increments when inexpensive success remains possible but would invite rapid imitation. Failures make a breakthrough more costly, yet can also make subsequent entry less profitable. Investment increments can therefore rise even as technological prospects deteriorate. Product-market profits determine whether this transition occurs or whether experimentation stops earlier. The same incentive to deter entry through R\&D choices can also cause innovation policies, such as rewards for first success or broader patent protection, to backfire.

\vspace{1.5em}



\end{abstract}
\newpage

\pagenumbering{arabic} 

\section{Introduction}

A successful breakthrough reveals a feasible approach that future competitors can follow. Competitors must still finance their own R\&D, but this information reduces the uncertainty they face. A pioneer therefore cares about how its choice of approach affects both its own probability of success and subsequent entry. Success with an inexpensive approach gives competitors a cheap and proven way to enter, while success with an expensive approach makes imitation costly. Competitors can try cheaper alternatives, but their feasibility remains uncertain. The pioneer may therefore choose a more expensive approach to reduce the probability of subsequent entry. We study how this strategic consideration shapes sequential R\&D and the effects of innovation policy.

To illustrate the mechanism, consider two firms that experiment sequentially. Each firm chooses between two R\&D approaches with different costs and uncertain prospects of success:
\begin{center}
\setlength{\tabcolsep}{12pt}
\footnotesize
\renewcommand{\arraystretch}{1.3}
\begin{tabular}{lcccc}
\hline\hline
 & & Prior probability & \multicolumn{2}{c}{Prior expected net payoff} \\
\cline{4-5}
Approach & R\&D cost & of feasibility & Monopoly & Duopoly \\
\hline
Cheap ($L$)     & 1 & $0.5$ & $14$ & $2$ \\
Expensive ($H$) & 5 & $0.5$ & $10$ & $-2$ \\
\hline\hline
\end{tabular}
\end{center}
The approaches are independently feasible, and each approach’s feasibility is common to both firms. Firm 2 observes Firm 1's choice and outcome before acting. Each firm must pay for the approach it uses, even if the other firm has already shown that it works. 
A successful firm earns 30 if it is the only producer and 6 if both firms succeed. A company that fails does not receive revenue. The cheap approach is more attractive along every dimension: it has a lower R\&D cost, the same probability of success, and a higher expected net payoff under either market structure.

Consider Firm 2's response to Firm 1's success. If Firm 1 succeeds with the cheap approach, Firm 2's best response is to repeat it, earning $6-1=5$. If Firm 1 succeeds with the expensive approach, Firm 2 can repeat it for a net payoff of $6-5=1$. But it is more profitable to try the cheap approach, which remains feasible with probability $0.5$, for an expected net payoff of $2$. 

Firm 1 anticipates this response. If it chooses the cheap approach, it receives the duopoly payoff whenever it succeeds. Its expected net payoff is $2$. If it chooses the expensive approach, it succeeds with the same probability $0.5$, but then has a $0.5$ probability of retaining monopoly because Firm 2 may fail with the cheap approach. Its expected net payoff is
$0.5\cdot\left(0.5\cdot 30+0.5\cdot 6\right)-5=4$.
Firm 1 therefore chooses the expensive approach. Importantly, Firm 1's choice does not affect Firm 2's action following a successful innovation: Firm 2 chooses $L$ in either case. Instead, it affects what Firm 2 learns from the leader's success. A success with $L$ guarantees successful entry by Firm 2, whereas a success with $H$ leaves Firm 2's probability of successful entry at only $0.5$. Thus, the leader limits future competition by choosing an R\&D approach whose success generates information less favorable to the follower's entry. This benefit arises even though the follower chooses $L$ after either successful experiment.

We develop a model in which infinitely many firms arrive sequentially, and each chooses among a spectrum of R\&D approaches indexed by their expenditure requirements. The expenditure index captures technological similarity, allowing us to study how closely followers imitate a successful leader. Following the proven approach closely offers a high probability of success but requires similar expenditure. Departing further can reduce expenditure at the cost of greater uncertainty. The pioneer's choice therefore shapes both the approaches future competitors pursue and their probability of successful entry. In the general model, the pioneer's choice can also affect whether subsequent firms experiment and which approaches they pursue.

Feasibility is governed by an unknown common threshold: an approach succeeds if its expenditure reaches the threshold. A failure rules out less expensive approaches, while a success establishes a feasible approach and leaves open whether cheaper variants can work. Before the first success, firms undertake \emph{proof-of-concept} experimentation. Afterward, potential entrants can repeat a proven approach or explore less resource-intensive variants through \emph{method optimization} experimentation. The market supports a limited number of profitable producers, with profits taken as given and decreasing in the number of producers.

We first study a two-firm model to isolate the incentive to influence subsequent entry through the choice of approach. Our benchmark is full appropriation: the investment a firm would choose if success always yielded monopoly profits. When imitation is attractive, the leader may accommodate entry and invest below this benchmark, a response we call strategic \emph{undershooting}. Alternatively, it may invest above the benchmark to make imitation expensive and leave cheaper alternatives uncertain. We call this response strategic \emph{overshooting}. If entry is already unprofitable at the benchmark, the leader has no reason to distort its investment.

The infinite-horizon model shows that experimentation can begin slowly when technological prospects are favorable and become more aggressive as those prospects deteriorate. Initially, an inexpensive breakthrough remains possible, leaving substantial room for profits. Yet precisely such a breakthrough would be cheap to imitate. Firms may therefore take small investment steps because they expect to share the returns from success with competitors. This strategic ``cold start'' can occur despite an attractive technological opportunity. Accumulating failures rule out inexpensive approaches and reduce the profits available from a breakthrough. At the same time, they can make subsequent entry less profitable, allowing a successful firm to retain more of those profits. Investment increments can consequently rise from below to above the full-appropriation benchmark, creating strategic ``overheating'' even as technological prospects deteriorate.

The equilibrium orders these responses as the failure frontier rises. Along a path of successive failures, undershooting can give way to overshooting,  followed by full appropriation, until this line of R\& D is abandoned. The full-appropriation phase arises when entry is already unprofitable following success at the benchmark investment. Some stages may be skipped, and experimentation can stop before overheating occurs. Product-market profits determine which path is taken. Holding monopoly profit fixed, low duopoly profit can make entry unprofitable from the outset, either naturally or following strategic overshooting. At intermediate duopoly profits, firms may initially accommodate competition and later switch to deterrence. At high duopoly profits, they may accommodate entry until experimentation stops. Product-market competition therefore determines whether adverse technological news induces more aggressive experimentation or ends the search.\footnote{Investment can be distorted in either direction because information spillovers affect the innovator's profits through subsequent competition. Anticipated imitation can depress investment, while the incentive to limit competitors' use of success information can raise it. These distortions differ from the free-riding and encouragement effects associated with learning from others' experiments \citep{bolton1999ecma,keller2010strategic}.}

The incentive to deter entry through R\&D choices can also cause policies intended to promote innovation to backfire. A larger reward for the first success can raise initial R\&D investment yet reduce the probability of an eventual breakthrough for two reasons. 
First, it encourages early firms to invest more, but their failure also raises the bar faster. Later firms then need less overshooting to limit the information revealed by success, reducing the highest investment ultimately attempted. Second, a higher reward can make the additional investment needed to limit information spillover worthwhile, inducing early firms to switch from undershooting to overshooting.  If these larger early experiments fail, they rule out more inexpensive approaches and can eliminate later attempts that would otherwise have occurred. The initial firms spend more, but the sequence of experiments explores a smaller range of technological possibilities before stopping.

Patent protection changes the same strategic trade-off by restricting the approaches available to followers. In the two-firm model, the leader's investment responds nonmonotonically to patent breadth. Effective protection can initially substitute for strategic expenditure, allowing the leader to lower its investment. Further increases in breadth can instead induce higher investment to deter entry around the protected range. With sufficiently broad protection, investment returns to the full-appropriation benchmark. Both policy exercises show why incentives to spend on an individual experiment must be considered together with their effects on subsequent experimentation and the probability of success.

\paragraph{Related Literature.}
Our paper relates to research on strategic information spillovers in R\&D races with winner-take-all rewards \citep{akcigit2016role, awaya2021startups, chen2022information, kim2023strategic,chatterjee2024strategic}. The closest papers are \cite{akcigit2016role} and \cite{awaya2021startups}. In the former, firms conceal dead-end discoveries so that rivals continue wasting resources on fruitless research rather than pursuing alternatives that could succeed. This incentive resembles our firms' incentive to direct competitors toward cheaper but less reliable approaches. In the latter, a less-informed firm learns from its better-informed rival's continued participation. The better-informed firm has less to learn in return and may exit earlier when pessimistic, leaving its rival to continue alone. This restraint is consistent with the strategic cold start in our model. Their model is a stopping game in which firms choose how long to continue a given research process. We allow firms to choose among a spectrum of approaches with different costs and correlated feasibility. This richer choice gives the pioneer a way to limit future competition without abandoning research and can also generate an overheating phase. 

In our model, R\&D approaches are indexed by cost, with nearby approaches having similar feasibility. This structure connects our paper with the literature using spatial search to model innovation   \citep{jovanovic1990long,callander2011searching,garfagnini2016social}.\footnote{Also, see recent developments such as \cite{cetemen2023collective,carnehl2025quest,urgun2025contiguous,bardhi2026recombinant}, and \cite{gori2026recombinant}.} Each technological approach can be viewed as an arm, with feasibility correlated across arms through a common unknown threshold. Experimenting with one approach therefore updates beliefs about other approaches and guides subsequent research. Related work examines how technological uncertainty interacts with product-market competition (See, e.g.,  \cite{callander2022novelty}). The closest paper in the spatial-learning literature is \cite{callanderinnovation}, which studies sequential entry and innovation on a rugged technological landscape. Entrants choose between innovating beyond the market frontier and exploring niches between existing products. A competitive fringe limits each entrant's profits to its period of entry, so later competition does not affect its returns. In our model, a successful firm remains exposed to subsequent entry. It may therefore choose an expensive approach to make imitation costly and leave cheaper alternatives uncertain. As failures accumulate, the incentive to limit competitors' use of success information changes, linking technological learning to the dynamics of strategic experimentation.

In our spatial-learning models, agents choose experiments to influence subsequent decision makers. This is related to \cite{callander2014preemptive}, which shows how a policymaker experiments to influence a successor's choices through the information the experiment reveals. Our infinite-horizon model studies how this strategic incentive changes in R\&D competition as failures accumulate and successive firms arrive. Our threshold-learning structure is related to \cite{chen2020revision} and \cite{chen2025peer}, in which agents learn about an unknown threshold from observed actions and outcomes. We study how this learning interacts with product-market competition when firms choose among technological approaches and anticipate entry by future competitors.

Finally, racing incentives, imperfect appropriation, and congestion can distort the allocation of research effort \citep{bryan2017direction,hopenhayn2021direction}. We focus on approaches to a common technological objective. The return an innovator can retain depends on what its success teaches future entrants and therefore evolves with the history of experimentation.

\section{Model} \label{sec:spatial-search}

\paragraph{Experimentation.}
Firms seek to develop a technology whose feasibility is governed by an unknown \emph{feasibility threshold} \(\hat c\). This threshold represents the minimum upfront expenditure required for a technological approach to be feasible. It is drawn once from a common prior distribution on \((0,+\infty)\). We assume that the threshold follows an exponential distribution with parameter $\lambda>0$. A higher $\lambda$ places more probability on lower thresholds, corresponding to a technological environment in which feasibility can be achieved with less expenditure. 

Time is discrete, \(t=1,2,\ldots,T\). The horizon \(T\) may be any finite integer, or \(T=\infty\). In each period, a single potential firm arrives and chooses an R\&D investment $c_t\in[0,\infty)$. We interpret $c_t$ as selecting a technological approach---such as a manufacturing scale, design complexity, or production process---that requires an upfront expenditure $c_t$. Each firm must incur this one-time expenditure before attempting production with the chosen approach, regardless of whether its feasibility is already known. The choice \(c_t=0\) yields an expected payoff of zero at no cost, capturing the option to opt out.

\paragraph{Public History.}
All past experimentation choices and outcomes are publicly observed. An experiment with investment \(c_t>0\) succeeds if and only if it meets the feasibility threshold. Its outcome is
\[
x_t(c_t)=\mathbbm{1}\{c_t\ge\hat c\}.
\]
A \emph{failure} ($x_t=0$) therefore reveals that \(\hat c>c_t\), while a \emph{success} ($x_t=1$) reveals that \(\hat c\le c_t\). Firms that succeed enter the product market as active producers; those that fail exit the game immediately.

The \emph{public history} at the beginning of period \(t\) is the sequence of past experiments and results:
\[
    h^t = \big( (c_1, x_1), (c_2, x_2), \dots, (c_{t-1}, x_{t-1}) \big) \in \mathcal{H}^t,
\]
where $\mathcal{H}^t$ is the set of public histories. Given the monotonicity of the technology, the information in $h^t$ about the unknown threshold $\hat c$ is fully captured by two summary statistics:
\begin{enumerate}
    \item The \emph{Failure Frontier} \(\underline{c}(h^t) = \max \left( \{0\} \cup \{ c_\tau \mid x_\tau = 0, \tau < t \} \right)\). This represents the most expensive attempt that has failed, establishing the current strict lower bound on feasibility (\(\hat c > \underline{c}(h^t)\)).
    \item The \emph{Success Frontier} \(\overline{c}(h^t) = \min \left( \{\infty\} \cup \{ c_\tau \mid x_\tau = 1, \tau < t \} \right)\). This represents the cheapest attempt that has succeeded, establishing the current weak upper bound on the required expenditure (\(\hat c \le \bar{c}(h^t)\)).
\end{enumerate}
Initially, \(\underline c^1=0\) and \(\bar c^1=\infty\). We write \(\underline{c}^t\) and \(\bar{c}^t\) for \(\underline{c}(h^t)\) and \(\bar{c}(h^t)\), respectively, unless explicit reference to a particular history \(h^t\) is needed. These frontiers summarize all information about \(\hat c\): its posterior distribution is a truncated exponential supported on \((\underline c^t,\bar c^t]\).

\paragraph{Trial-and-Error Phases.}
Public histories naturally fall into two phases according to whether a successful experiment has occurred. Before any success \((\bar c^t=\infty)\), firms engage in \emph{proof-of-concept} experimentation, or outward search, by choosing investment levels above \(\underline c^t\), trading higher costs for the possibility of establishing feasibility. After the first success \((\bar c^t<\infty)\), firms enter the \emph{method optimization} phase, experimenting within \((\underline c^t,\bar c^t)\) to explore whether less resource-intensive variants of the proven approach can also succeed. Depending on the context, this may involve simplifying or modifying a formulation, an experimental procedure, or an industrial process to achieve a similar breakthrough at potentially lower cost.

This two-phase learning process captures experimentation in industries where R\&D accounts for a substantial share of the resources required to bring a new product or technology to market. Examples include pharmaceuticals, where firms explore alternative development strategies after a therapeutic concept has been validated, and artificial intelligence, where developers investigate whether a demonstrated capability can be achieved through less resource-intensive training methods. Following an approach closer to the proven one offers a higher probability of success but requires an investment \(c\) closer to \(\bar c^t\); pursuing a substantially cheaper alternative entails greater uncertainty about feasibility.

\paragraph{Market Payoffs.}
We focus on firms' R\&D decisions and take their post-entry profits under different market structures as given, abstracting from the details of product-market competition and production costs. For our analysis, it is sufficient to consider a market that supports at most two profitable firms. Let $N$ denote the total number of firms that eventually succeed. Each successful firm receives a gross market payoff determined by the final market structure:
\[
    \Pi(N) = \begin{cases} \Pi_1 & \text{if } N = 1 \text{ (Monopoly)}, \\ \Pi_2 & \text{if } N = 2 \text{ (Duopoly)}, \\ 0 & \text{if } N \ge 3 \text{ (Congestion)}. \end{cases}
\]
Here $\Pi_1 > \Pi_2 > 0$. Thus, the first successful firm receives $\Pi_1$ if no subsequent firm succeeds and $\Pi_2$ if one subsequent firm succeeds. Throughout, we assume \[\lambda\Pi_1>1,\] 
so that experimentation is profitable for an initial firm that fully appropriates the monopoly payoff. Throughout, a firm opts out whenever its maximal expected net payoff from entry is nonpositive. The monopoly premium $\Pi_1-\Pi_2$ gives a successful firm an incentive to deter subsequent entry, linking its R\&D choice to the competitive consequences of the information it reveals. 

\paragraph{Belief Updating.}
Under the exponential prior \(F(c)=1-e^{-\lambda c}\), the conditional probability of success at investment \(c\in(\underline c^t,\bar c^t]\) is
\begin{equation}\label{eq:general-success}
\Pr(\text{success at } c\mid h^t)
=
\frac{F(c)-F(\underline c^t)}
{F(\overline c^t)-F(\underline c^t)}
=
\frac{1-e^{-\lambda(c-\underline c^t)}}
{1-e^{-\lambda(\overline c^t-\underline c^t)}},  \quad \text{for } c \in (\underline{c}^t, \bar{c}^t].
\end{equation}
We restrict attention to actions in \((\underline c^t,\overline c^t]\). Any \(c>\overline c^t\) succeeds for sure but is dominated by \(\overline c^t\), while any \(c\le \underline c^t\) fails for sure and is dominated by opting out.

In the proof-of-concept phase, the residual threshold $\hat c-\underline c^t$, conditional on $\hat c>\underline c^t$, follows the original exponential distribution. The success probability is therefore $1-e^{-\lambda(c_t-\underline c^t)}$, depending only on the incremental investment $c_t-\underline c^t$. The optimal increment may nevertheless depend on the failure frontier, which affects both the firm's total expenditure and subsequent firms' entry incentives.

\section{Two-Firm Analysis}\label{sec:two-firm}

To clarify the central trade-off in the model, we first consider a simplified environment with two firms $T=2$, and firms $1$ and $2$ move sequentially. Firm 2 observes Firm 1's experimentation choice and outcome before acting; hence, we refer to Firm 1 as the leader and Firm 2 as the follower.

\subsection{Follower's Problem}\label{subsec:follower}

We follow backward induction and begin with Firm 2's optimal response to the leader's experimentation outcome. 

\paragraph{After Failure.}

Suppose Firm 1 fails at \(c_1\). The failure frontier updates to \(c_1\), implying that the minimum feasible cost is known to exceed \(c_1\). By the memoryless property of the exponential distribution, the residual uncertainty beyond $c_1$ is identical to the original experimentation problem. For any choice $c_2\ge c_1$, the probability of the breakthrough is $
\Pr(\hat c\le c_2\mid \hat c>c_1)
=
1-e^{-\lambda (c_2-c_1)}$, 
which only depends on the corresponding incremental step $\Delta =c_2-c_1$. Therefore, if Firm 2 decides not to take the outside option, its problem can be formulated as
\[
V(c_1)=\max_{\Delta \ge0}
\left(1-e^{-\lambda \Delta}\right)\Pi_1-(c_1+\Delta),
\]
Since $c_1$ enters only as a constant, it does not affect the optimal choice of $\Delta$; it only shifts the value of the continuation problem. The interior solution is
$
\Delta^*=\frac1\lambda\ln(\lambda\Pi_1)$. 
It is adopted only if the resulting continuation value is strictly positive (i.e., $V(c_1)>0$); otherwise, Firm 2 simply exits. It can be derived that, following failure up to $c_1$, Firm 2 experiments with
\[
r_2(c_1,0)
=
\begin{cases}
c_1+\frac1\lambda\ln(\lambda\Pi_1) & \text{ if } c_1
<
\Pi_1-\frac{1+\ln(\lambda\Pi_1)}{\lambda}.\\
0 & \text{ otherwise}
\end{cases}
\]

\paragraph{After Success.}

Suppose instead that Firm 1 succeeds at \(c_1\). The follower infers that
$
\hat c\in(0,c_1]$, 
and can always guarantee success by imitating the leader's technology at cost \(c_1\). Alternatively, it may search for a cheaper implementation by choosing \(c_2<c_1\). The follower solves

\begin{equation}\label{eq:firm2-obj-success}
W(c_1)=\max_{0\le c_2\le c_1}
\;
\frac{1-e^{-\lambda c_2}}
{1-e^{-\lambda c_1}}
\Pi_2
-c_2.
\end{equation}

Unlike Firm 1's problem, the follower trades off the certainty of imitation against the possibility of discovering a cheaper feasible technology. By simple algebra, the follower's optimal response is
\begin{equation}\label{follower}
r_2(c_1,1)
=
\begin{cases}
0,
&
\text{if }
\Pi_2 \le \frac{1 - e^{-\lambda c_1}}{\lambda},
\\[1em]
\frac1\lambda
\ln\!\left(
\frac{\lambda\Pi_2}
{1-e^{-\lambda c_1}}
\right),
&
\text{if }
\frac{1 - e^{-\lambda c_1}}{\lambda}
<
\Pi_2
<
\frac{e^{\lambda c_1}-1}{\lambda},
\\[1em]
c_1,
&
\text{if }
\Pi_2
\ge
\frac{e^{\lambda c_1}-1}{\lambda}.
\end{cases}
\end{equation}
For a given $c_1$, low duopoly profits lead the follower to exit, high profits induce imitation, and intermediate profits induce experimentation with a cheaper approach. Within the interior experimentation region, a higher $c_1$ makes cheaper alternatives less likely to succeed. The follower consequently lowers its investment and accepts a greater risk of failure. A more expensive proof of concept thus discourages entry both by making imitation costly and by leaving cheaper alternatives more uncertain.

\subsection{Leader's Problem}\label{subsec:strategic-two}

The leader anticipates the follower's response and solves
\[
    \max_{c_1\ge0}
    (1-e^{-\lambda c_1})
    \left[\Pi_1-p(c_1)(\Pi_1-\Pi_2)\right]-c_1,
\]
where
$
    p(c_1)=\frac{1-e^{-\lambda r_2(c_1,1)}}{1-e^{-\lambda c_1}},
     \forall c_1>0$ 
is the follower's probability of successful entry conditional on the leader's success, with $r_2$ given by \eqref{follower}. We set $p(0)=0$, which does not affect the payoff from opting out. The leader trades off the cost of a more expensive experiment against its higher probability of success and the prospect of preserving monopoly rents.

As a benchmark, suppose that success yields the monopoly payoff regardless of subsequent entry. The \emph{full-appropriation} investment is
\begin{equation}\label{full appropriation}
    c^{FA}
    =\frac{1}{\lambda}\ln(\lambda\Pi_1)=
    \arg\max_{c\ge 0}
    \left\{
        (1-e^{-\lambda c})\Pi_1-c
    \right\}.
\end{equation}
We call investment above $c^{FA}$ \emph{strategic overshooting}, and positive investment below $c^{FA}$ \emph{strategic undershooting}.

\begin{prop}\label{prop:strategic-leader}

For $\Pi_1 > \frac{\kappa}{\lambda}$, where $\kappa>1$ solves $\kappa-1=\ln(2\kappa-1)$, the strategic leader's equilibrium choice is
\[
c_1^*
=
\begin{cases}
\frac{1}{\lambda}\ln(\lambda\Pi_1)=c^{FA},
&
\text{if } \Pi_2\le \underline\Pi_2^-,
\\[1em]
\frac{1}{\lambda}\ln(\frac{1}{1-\lambda\Pi_2})>c^{FA},
&
\text{if } \underline\Pi_2^-<\Pi_2 < \underline\Pi_2^+,
\\[1em]
\frac1\lambda \ln\left(\lambda\Pi_1+\frac{\Pi_1}{\Pi_2}-1\right)>c^{FA},
&
\text{if } \underline\Pi_2^+ \leq \Pi_2<\overline\Pi_2,
\\[1em]
\frac{1}{\lambda}\ln(\lambda\Pi_2)<c^{FA},
&
\text{if } \Pi_2\ge \overline\Pi_2,
\end{cases}
\]
where $
    \underline \Pi_2^-
    =
    \frac{1}{\lambda}-\frac{1}
    {\lambda^2\Pi_1},
    \underline \Pi_2^+
    =
    \frac{\sqrt{(\lambda\Pi_1)^2-\lambda\Pi_1+1}-1}
    {\lambda(\lambda\Pi_1-1)}, 
    \text{ and }
    \overline \Pi_2
    <
    \Pi_1
    \text{ solves }
        \frac{\Pi_1}{\Pi_2} - 1 = \ln\left( \frac{\lambda\Pi_1 + \frac{\Pi_1}{\Pi_2} - 1}{\lambda \Pi_2} \right)$.

\end{prop}

Proposition \ref{prop:strategic-leader} characterizes the equilibrium for sufficiently large $\Pi_1$.\footnote{For smaller values of $\Pi_1$, the equilibrium follows the same broad pattern, with an additional exit region emerging below $\Pi_2=1/\lambda$. For brevity, we leave the detailed characterization and discussion of this case to Appendix \ref{subsec:smallpi1}.} Whether the leader overshoots or undershoots depends on the product-market profit structure. Holding $\Pi_1$ fixed, sufficiently low $\Pi_2$ makes entry unprofitable following success at $c^{FA}$, so the leader has no reason to distort investment. At sufficiently high $\Pi_2$, it instead accommodates imitation and invests according to the duopoly payoff. Within this undershooting region, the gap
\[
    c^{FA}-c_1^*
    =
    \frac{1}{\lambda}\ln\left(\frac{\Pi_1}{\Pi_2}\right),\]
increases with $\Pi_1/\Pi_2$ and decreases with $\lambda$: rent dissipation has a larger effect on investment when technological progress is difficult.

At intermediate $\Pi_2$, the leader overshoots to protect monopoly rents. In the lower-intermediate region, it chooses the smallest investment that deters entry; the follower exits because entry yields zero net payoff. In the upper-intermediate region, complete deterrence is too costly, and the leader instead tolerates a positive probability of successful entry. Within this interior overshooting region, the gap is
\[
    c_1^* - c^{FA}
    =
    \frac{1}{\lambda}
    \ln\left(
        1+\frac{\Pi_1/\Pi_2-1}{\lambda\Pi_1}
    \right).
\]
It increases with $\Pi_1$ and decreases with $\Pi_2$ and $\lambda$. A more valuable monopoly strengthens the incentive to deter entry, while more attractive duopoly profits or easier technological progress reduce the additional investment chosen to preserve it.

\section{Infinite-Horizon Analysis}\label{sec:N-firm}
We now turn to the infinite-horizon model. Recall that the path of experimentation can be broken down into two phases. Once the first successful innovation establishes a proof of concept, subsequent entrants engage in method optimization. We first characterize this method-optimization phase, showing that it is finite and determined by the failure and success frontiers at the first breakthrough. We then return to the pioneer’s experimentation problem and characterize the equilibrium choice of the initial technology.

\subsection{ Dynamics of Method Optimization R\&D}

Our goal is to determine the probability that a second firm eventually succeeds after the first breakthrough. This probability governs the pioneer's expected return from a success. We begin with the continuation problem at a search window satisfying
$
    \hat c\in(\underline c^t,\bar c^t].
$
The upper frontier $\bar c^t$ remains fixed until a second success occurs, while each failed method-optimization attempt raises the lower frontier $\underline c^t$. Since every subsequent entrant solves the same optimization problem given the current search window, we suppress time indices throughout this subsection whenever possible.

Consider a firm facing a search window $(\underline c,\bar c]$. Since there is only one profitable position remaining, the firm's problem is static. It may exit, imitate the known successful technology at cost $\bar c$, or conduct method-optimization experimentation by choosing a cost $c\in(\underline c,\bar c)$. The firm's problem is
\[
W(\underline c,\bar c)
=
\max
\left\{
0,\;
\Pi_2-\bar c,\;
W^{\mathrm{exp}}(\underline c,\bar c)
\right\}.
\]
where
\[
W^{\mathrm{exp}}(\underline c,\bar c)
=
\sup_{\underline c<c<\bar c}
\left[
\frac{e^{-\lambda\underline c}-e^{-\lambda c}}
     {e^{-\lambda\underline c}-e^{-\lambda\bar c}}
\Pi_2-c
\right]
\]
denotes the value of interior method-optimization experimentation alone. If
$
W^{\mathrm{exp}}(\underline c,\bar c)>
\max\{0,\Pi_2-\bar c\}$, the firm experiments with $c'$, satisfying 
first-order condition
\begin{equation}\label{failure_cut}
    e^{-\lambda c'}
    =
    \frac{e^{-\lambda\underline c}-e^{-\lambda\bar c}}
         {\lambda\Pi_2},
\end{equation}
If this experiment fails, $c'$ becomes the next failure frontier, while the success frontier remains fixed. As the failure frontier rises, the remaining search window shrinks. For any given investment below $\bar c$, the conditional probability of success falls, reducing the value of experimentation. Hence, each failed method-optimization attempt makes further experimentation less valuable relative to exit and imitation. The following lemma formalizes the implication that the method-optimization phase cannot last indefinitely.

\begin{lemma}[Finite Method-Optimization Phase]
\label{lem:finite_cost_reduction}

Fix an initial method-optimization window $(\underline c^t,\bar c]$. Along any path of failed interior method-optimization experiments, let
$
    \underline c^t,\underline c^{t+1},\underline c^{t+2},\ldots$
denote the induced sequence of failure frontiers. Then:

\begin{enumerate}
    \item The failure frontiers evolve according to the recursive formula \eqref{failure_cut}. Moreover, the sequence is increasing with increasing gaps:
    \[
        \underline c^{t+n+1}>\underline c^{t+n}
        \quad\text{and}\quad
        \underline c^{t+n+1}-\underline c^{t+n}
        >
        \underline c^{t+n}-\underline c^{t+n-1}
    \]
    for all $n\ge1$ for which experimentation remains interior.

    \item  Method-optimization experimentation occurs for at most $n^*$ additional failed attempts, where 
    \begin{equation}\label{cutoff-number}
        n^*
        =
        \min\left\{
        n\ge0:
        W^{\mathrm{exp}}(\underline c^{t+n},\bar c)
        \leq 
        \max\{0,\Pi_2-\bar c\}
        \right\}.
    \end{equation}
    Thereafter, either the next entrant imitates $\bar c$ and the second market position is filled, or all remaining entrants exit.
\end{enumerate}

\end{lemma}

When interior experimentation continues after a failure, the next entrant optimally chooses a higher investment, moving closer to the proven approach. This raises its conditional probability of success but leaves less scope for expenditure savings. The additional expenditure outweighs the benefit of the higher success probability, reducing the net value of further experimentation. The recursion in \eqref{failure_cut} also implies that the gaps between successive failure frontiers increase. Since these expanding steps must remain within the bounded search window, only finitely many failed interior experiments can occur before imitation or exit becomes optimal.

Lemma \ref{lem:finite_cost_reduction} highlights the role of the initial success frontier $\bar c$. When $\Pi_2-\bar c>0$, imitation is a profitable outside option, and the method-optimization phase necessarily ends with a second successful entrant: the entrant either succeeds through method-optimization experimentation or eventually imitates the pioneer's known successful technology. By contrast, when $\Pi_2-\bar c\le0$, imitation is not profitable. In that case, if method-optimization experimentation does not succeed before it becomes unattractive, the phase ends with exit. Thus, the pioneer’s initial success frontier determines whether failed method-optimization dynamics ultimately culminate in entry or leave the pioneer as a monopolist.

Lemma~\ref{lem:finite_cost_reduction} also yields the probability that the method-optimization phase eventually produces a second successful entrant. Let $p(\underline c,\bar c)$ denote this probability. Then
\[
p(\underline c,\bar c)
=
\begin{cases}
1,
& \text{if } \Pi_2>\bar c, \\[0.9em]
0,
& \text{if } W(\underline c,\bar c)=0, \\[0.9em]
\frac{
    e^{-\lambda\underline c}
    -
    e^{-\lambda\underline c_{n^*}}
}{
    e^{-\lambda\underline c}
    -
    e^{-\lambda\bar c}
},
& \text{otherwise.}
\end{cases}
\]
where $n^*$ is given by \eqref{cutoff-number}, with $\underline c_0=\underline c$ and subsequent failure frontiers generated by \eqref{failure_cut}. If $W(\underline c,\bar c)=0$, the next firm opts out and no further learning occurs. Otherwise, when imitation is not profitable, the probability of eventual entry is the posterior probability that the threshold is reached before experimentation stops. Thus, $p(\underline c,\bar c)$ summarizes the competitive consequences of the pioneer's success.

\begin{lemma}\label{lem:p-comparative-statics}

Within any region in which the stopping index of the method-optimization phase $n^*$ is
constant, the probability \(p(\underline c,\bar c)\) is increasing in the failure
frontier \(\underline c\) and decreasing in the success frontier \(\bar c\).
\end{lemma}

The intuition is straightforward. A higher failure frontier eliminates more
low-cost values of the threshold and shifts posterior mass closer to the known
successful technology. Conditional on the same continuation regime, this makes it
more likely that method-optimization experimentation succeeds before the phase stops.
By contrast, a higher success frontier makes the proven technology more expensive
and widens the remaining uncertainty about how cheaply the technology can be
implemented. Conditional on the same continuation regime, this lowers the
probability that future entrants successfully reduce costs.

These comparative statics hold within a fixed continuation regime. Changes in the number of attempts before stopping can generate jumps in $p$, so the lemma does not establish global monotonicity. Technical regularity and existence of an optimal proof-of-concept choice are discussed in Appendix~\ref{subsec:entry-regularity}.

\subsection{Dynamics of Proof-of-Concept R\&D}

We now return to histories at which no successful innovation has yet occurred.
At such a history, public information is summarized by the failure frontier
$\underline c$, while the success frontier remains infinite. A firm that arrives
at this history may exit, or choose an experimentation level $c>\underline c$.
By the memoryless property of the exponential prior, the probability of success
depends only on the incremental reach $c-\underline c$:
\[
    \Pr(\hat c\leq c\mid \hat c>\underline c)
    =
    1-e^{-\lambda(c-\underline c)}.
\]

If the firm succeeds at $c$, it becomes the incumbent monopolist and establishes
the method-optimization window $(\underline c,c]$ for future entrants. The continuation
analysis in the previous subsection implies that the probability that future
method-optimization eventually produces a second successful entrant is
$p(\underline c,c)$. Hence the successful firm appropriates the monopoly payoff
$\Pi_1$ with probability $1-p(\underline c,c)$ and the duopoly payoff $\Pi_2$
with probability $p(\underline c,c)$. Its expected continuation payoff following
success is therefore
\[
    \Pi_1-p(\underline c,c)(\Pi_1-\Pi_2).
\]

Thus, at a proof-of-concept history with failure frontier $\underline c$, the
arriving firm solves
\[
    V(\underline c)
    =
    \max\left\{
        0, V^{\text{exp}}(\underline c)
    \right\},
\]
where
\[
V^{\text{exp}}(\underline c)=\ 
        \sup_{\Delta>0}
        \left[
            \left(1-e^{-\lambda\Delta}\right)
            \left(
                \Pi_1-p(\underline c,\underline c+\Delta)(\Pi_1-\Pi_2)
            \right)
            -\underline c-\Delta
        \right]
\]
denotes the value function of proof-of-concept experimentation and  $\Delta>0$ is the experimentation incremental step.  

Repeated failures continue to push the failure frontier upward. In the
proof-of-concept phase, however, the memoryless property of the exponential prior
no longer implies that firms take a constant incremental step. Although the
residual uncertainty above the current failure frontier is statistically
stationary, the value of a successful experiment is not: a success at
$\underline c+\Delta$ creates the method-optimization window
$(\underline c,\underline c+\Delta]$, and the probability
$p(\underline c,\underline c+\Delta)$ that this window eventually generates a
second entrant depends on the level of the frontier. The optimal increment may
therefore vary with the history. Nevertheless, the proof-of-concept phase cannot
survive indefinitely after repeated failures. Once the failure frontier is high
enough, experimentation is unprofitable; and before that point, any profitable
experiment must advance the frontier by a bounded positive amount.

\begin{lemma}[Finite Proof-of-Concept Phase]\label{lem:finite_proof_of_concept}
Suppose that the proof-of-concept problem admits an optimal increment whenever
experimentation is profitable. Along any history with no successful innovation,
the proof-of-concept phase ends after finitely many failed experiments.
\end{lemma}

As in the two-firm model, we use the full-appropriation solution as the reference
point for measuring strategic distortions in the proof-of-concept path. The
full-appropriation increment is
\[
    \Delta^{FA}=\frac{1}{\lambda}\ln(\lambda\Pi_1),\] 
which is the step a firm would choose if a successful innovation allowed it to
appropriate the full monopoly value independently of the information revealed to
future entrants.

In the dynamic environment, the strategic distortion can go in either direction.
A firm may overshoot the full-appropriation increment to raise the
success frontier inherited by future entrants. This makes direct imitation less
attractive and reduces the probability that later method-optimization experimentation
eventually produces a second successful entrant. In this case, a higher
proof-of-concept cost serves as a rent-preservation device. Conversely, a firm may undershoot when discouraging subsequent entry is too costly relative to the monopoly rents it would preserve. The firm then accommodates eventual duopoly and chooses its experimentation increment based on the duopoly payoff $\Pi_2$, resulting in a smaller increment than under full appropriation.

\begin{prop} \label{prop:infinite-leader} [Overshooting and Undershooting in the Proof-of-Concept Phase]
Consider a proof-of-concept history with failure frontier $\underline c$. There exists a series of cutoffs $0 \leq \underline c_U \leq \underline c_M \leq \underline c_I$ such that the equilibrium investment satisfies
\[
\begin{cases}
c^*<\underline c+\Delta^{FA},
& \text{if } \underline c<\underline c_U,
\\
c^*>\underline c+\Delta^{FA}\text{ or }c^*=0,
& \text{if } \underline c_U\leq\underline c<\underline c_M,
\\
c^*=\underline c+\Delta^{FA},
& \text{if } \underline c_M\leq\underline c<\underline c_I,
\\
c^*=0,
& \text{if } \underline c\geq\underline c_I.
\end{cases}
\]
\end{prop}

\begin{figure}[htp]
\begin{center}\footnotesize
\begin{tikzpicture}[x=1cm,y=1cm]
    \draw[->,semithick] (0,0) -- (12.3,0) node[right] {$\underline c$};
    \draw (0,-0.09) -- (0,0.09) node[above=3pt] {$0$};
    \draw (3,-0.09) -- (3,0.09) node[above=3pt] {$\underline c_U$};
    \draw (6,-0.09) -- (6,0.09) node[above=3pt] {$\underline c_M$};
    \draw (9,-0.09) -- (9,0.09) node[above=3pt] {$\underline c_I$};
    \node[below=12pt,align=center,font=\small] at (1.5,0) {\scriptsize Undershooting};
    \node[below=12pt,align=center,font=\small] at (4.5,0) {\scriptsize Overshooting or Exit};
    \node[below=12pt,align=center,font=\small] at (7.5,0) {\scriptsize Full Appropriation};
    \node[below=12pt,align=center,font=\small] at (10.5,0) {\scriptsize Exit};
\end{tikzpicture}
\caption{Proof-of-Concept Experimentation}
\label{fig-over-under}
\end{center}
\end{figure}
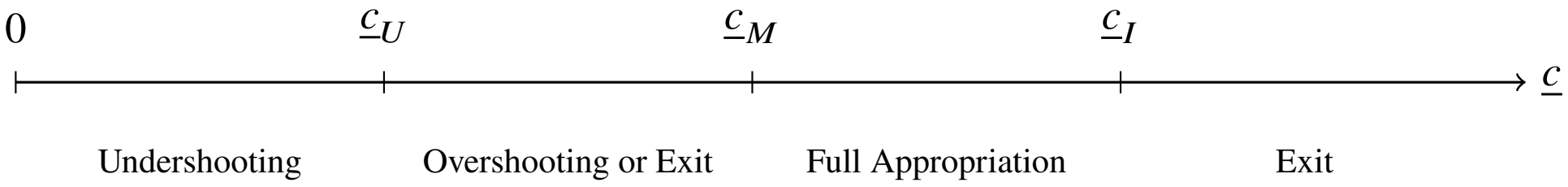

Figure \ref{fig-over-under} illustrates the ordering of investment regimes as the failure frontier rises. Some regions may be empty.

At low failure frontiers, an inexpensive success makes imitation profitable and ensures eventual duopoly. The current firm therefore invests according to the duopoly payoff and undershoots. As the frontier rises, imitation becomes too expensive, leaving followers to try cheaper, uncertain alternatives. The current firm may then overshoot to make its success less informative about those alternatives and reduce the probability of successful entry.

Experimentation may instead stop in this intermediate region, even while it would remain profitable under full appropriation. This occurs when accommodation is unprofitable, and no overshooting strategy yields a positive expected net payoff. Exit generates no information, so later firms face the same problem and also opt out. The later full-appropriation region is then never reached along that path.

If experimentation continues to sufficiently high failure frontiers, success at $\underline c+\Delta^{FA}$ already leaves subsequent entry unprofitable. The firm retains monopoly rents without distorting investment, and its increment returns to $\Delta^{FA}$. Eventually, even the monopoly payoff cannot cover experimentation costs, and the firm exits. Since each failed experiment raises the failure frontier, the ordering across states implies the following ordering along an all-failure path.

\begin{corollary}\label{coro:infinite-dynamics}
Along any equilibrium path of successive failures, the investment regimes occur in the order of undershooting, overshooting, and full appropriation, followed by permanent exit. Any of the first three regimes may be absent.
\end{corollary}

The corollary shows how experimentation can move from a strategic ``cold start'' to ``overheating.'' Small initial increments need not reflect pessimism: inexpensive approaches remain possible, so the opportunity may be attractive. Yet precisely an inexpensive success would invite imitation, limiting the returns the firm can retain. As failures rule out cheaper approaches, establishing feasibility becomes more costly, but protecting monopoly rents may become easier. Firms may therefore increase their increments beyond $\Delta^{FA}$ even as the technological opportunity deteriorates. This transition occurs only if experimentation remains profitable; otherwise, the industry stops before overheating emerges. The next subsection examines how product-market profits shape these paths.

\subsection{Monopoly Profit Premium and R\&D Dynamics}

The preceding subsection establishes an ordering of experimentation regimes, but some stages may be skipped. The product-market profit structure therefore generates different equilibrium paths of proof-of-concept experimentation. We report the detailed classification across combinations of $\Pi_1$ and $\Pi_2$, including immediate exit, in Appendix~\ref{subsec:profit-paths}. Here, holding $\Pi_1$ and $\lambda$ fixed, we organize the main patterns by the size of the monopoly profit premium $\Pi_1-\Pi_2$ and the point at which entry deterrence appears along the path. The distinction between natural deterrence, strategic overshooting, and accommodation parallels Proposition~\ref{prop:strategic-leader}; the infinite-horizon model reveals how failure histories can induce transitions between these behaviors.

\paragraph{High Monopoly Premium: Deterrence from the Outset.}
When $\Pi_2$ is low, successful follow-on entry offers followers a relatively small reward, while the current firm has much to gain from retaining monopoly. If $\Pi_2$ is sufficiently low, the full-appropriation investment already makes subsequent entry unprofitable. Firms then choose the increment $\Delta^{FA}$ from the outset and continue doing so until experimentation becomes unprofitable. At somewhat higher $\Pi_2$, entry becomes a credible threat, but protecting monopoly rents can still justify additional expenditure. The initial firm then overshoots, making its success less informative about cheaper feasible alternatives. Following further failures, the path may return to full appropriation once entry is naturally deterred, or end before reaching that region. Thus, a high monopoly premium can lead either to natural deterrence or to strategic overshooting from the outset. A strong incentive to preserve monopoly rents need not require investment above the full-appropriation level.

\paragraph{Medium Monopoly Premium: From Accommodation to Deterrence.}
At intermediate values of $\Pi_2$, the initial firm may accommodate eventual duopoly and undershoot because follow-on entry is attractive and costly to discourage. Repeated failures make experimentation more expensive for the current firm, but also make it harder for followers to exploit a future success. If experimentation remains profitable, the path can consequently move from accommodation to deterrence. One possibility is a transition to overshooting: firms increase their experimentation increments beyond $\Delta^{FA}$ to protect monopoly rents, potentially returning to full appropriation after further failures. Another is a direct transition to full appropriation when a failed experiment moves the frontier past the overshooting region. The distinctive implication is that adverse technological news can induce a larger experimentation increment and a change in the firm's response to future competition. This transition is driven by the prospect of retaining the returns to success; product-market payoffs remain known throughout.

\paragraph{Low Monopoly Premium: Accommodation until Exit.}
When $\Pi_2$ is high relative to $\Pi_1$, followers have strong incentives to enter, while preventing entry preserves relatively little additional profit. Firms may therefore accommodate competition throughout the proof-of-concept phase. Failures continue to raise expenditure requirements, but the current firm's participation constraint can bind before either strategic or natural deterrence becomes relevant. The path then moves from undershooting directly to exit, with neither overshooting nor full appropriation appearing along it. Thus, initial accommodation need not give way to a later phase of aggressive experimentation: the industry can stop experimenting even while research would remain profitable under full appropriation. Together with the preceding case, this distinguishes two dynamic outcomes following an initial decision to accommodate entry: eventual deterrence or termination before deterrence is reached.

\paragraph{Product-Market Determinants.}
Although the model takes $\Pi_1$ and $\Pi_2$ as given, the monopoly profit premium can be interpreted in terms of product substitutability, the overlap between the markets firms can profitably serve, and constraints on expanding supply. Close substitutes competing for the same customers can generate a large premium when a single firm can serve a broad market at low incremental cost. Market segmentation, convex production costs, or capacity constraints can instead leave entrants serving different customers or previously unmet demand, limiting the erosion of incumbent profits. Pharmaceuticals with close therapeutic substitutes and low manufacturing costs, and some standardized mass-market software products, illustrate the high-premium case: a successful innovator can cover a large market, while a close competitor can contest much of that same demand. Differentiated enterprise applications or specialized industrial equipment may exhibit a more moderate premium when customer requirements, integration costs, or service relationships preserve profits after entry. Shale oil extraction provides a possible low-premium case (\cite{balke2024oil}): exclusive access to a particular extraction method need not confer control over the broader oil market, and adoption by other small producers may have little effect on the price the innovator receives.

\section{Policy Intervention and Innovation}

This section examines the policy implications of strategic trial and error. We show that policies intended to promote R\&D may have unintended adverse effects by altering firms' strategic experimentation choices.\footnote{Innovation policy in the real world involves several objectives that may conflict, including encouraging technological breakthroughs and promoting product-market competition to benefit consumers. An optimal policy must weigh these considerations together with the costs of R\&D, which are beyond the scope of this paper.}

\subsection{Rewarding the Pioneer}\label{subsec:rewardinno}

Research prizes are a common instrument for encouraging innovation \citep{taylor1995digging,che2003optimal,halac2017contests}. This section considers a prize awarded to the first firm that achieves a technological breakthrough, regardless of subsequent entry. While a larger prize strengthens the incentive to innovate, it also changes the pioneer's incentive to deter future competition through its choice of R\&D approach. We show that increasing the prize can reduce the probability of an eventual breakthrough.

Specifically, suppose that an innovation prize $\Pi^\ast$ is paid to whichever firm first succeeds. Thus the pioneer’s total payoff of success is $\Pi_1 + \Pi^\ast$ under monopoly and $\Pi_2+\Pi^\ast$ under duopoly; the follower’s payoff of success remains $\Pi_2$. Let $c_{\mathrm{last}}$ denote the highest investment attempted along the equilibrium path on which every experiment fails. Any threshold below this investment would be crossed by one of the experiments on that path. The probability of at least one successful innovation is therefore
\[
\Pr(\text{eventual success})
=F(c_{\mathrm{last}})
=1-e^{-\lambda c_{\mathrm{last}}}.
\]
Thus, $c_{\mathrm{last}}$ measures how far equilibrium experimentation reaches into the unknown threshold distribution. It determines the probability of eventual success. 

\paragraph{Full-appropriation benchmark.}
If firms fully appropriate the monopoly payoff upon success, each chooses the increment $\Delta^{FA}=\log\lambda(\Pi_1+\Pi^\ast)/\lambda$. Along the all-failure path, the $t$th firm therefore invests $c_t=t\Delta^{FA}$ and participates if
\[
t<\frac{\lambda(\Pi_1+\Pi^\ast)-1}{\log\lambda(\Pi_1+\Pi^\ast)}.
\]
Holding $\Pi_1$ and $\lambda$ fixed, a higher prize $\Pi^\ast$ raises the investment increment and relaxes the participation condition. The number of experiments therefore weakly increases, while each experiment reaches further. Consequently, when firm experimentation is not strategic, terminal investment and the probability of an eventual breakthrough both increase.

\paragraph{Strategic experimentation.}
With strategic trial and error, a higher $\Pi^\ast$ can instead reduce $c_{\mathrm{last}}$. The reason is two-fold. First, as $\Pi^\ast$ rises, an undershooting firm may now find it worthwhile to invest a bit more. Although this raises the firm's investment by itself, it also raises the failure frontier on the failure path and makes it easier for the followers to deter further entry, i.e., the followers are going to overshoot less. The overall effect makes $c_{\mathrm{last}}$ decrease smoothly in $\Pi^\ast$, at least for some regions. Second, a higher innovation prize raises the firm’s expected payoff and strengthens its incentive to invest, making the additional cost of limiting the information revealed by success easier to justify and potentially inducing a switch from undershooting to overshooting. Its larger investment raises its own probability of success and limits the competitive value of a successful experiment. If it fails, however, it also rules out more inexpensive approaches and leaves the next firm facing a higher failure frontier. The remaining experimentation opportunity may then be unprofitable, eliminating an attempt that would have occurred at the lower $\Pi^\ast$. This effect makes the $c_{\mathrm{last}}$ jump downward discontinuously at some $\Pi^\ast$. The result is summarized in Proposition \ref{prop:innoprize}.

\begin{prop}\label{prop:innoprize}
Fix any $\lambda>0$ and $\Pi_1$ such that $\lambda\Pi_1\geq1$.
There exist nonempty open intervals
$
\mathcal I\subset(0,\Pi_1)$, and 
$\mathcal J\subset(0,\infty)$, 
such that, for every
$\Pi_2\in\mathcal I$, the probability of at least one success strictly decreases
in $\Pi^\ast$ when $\Pi^\ast \in \mathcal J$.
\end{prop}

\begin{figure}[htbp]
    \centering
    \includegraphics[width=0.6\textwidth]
        {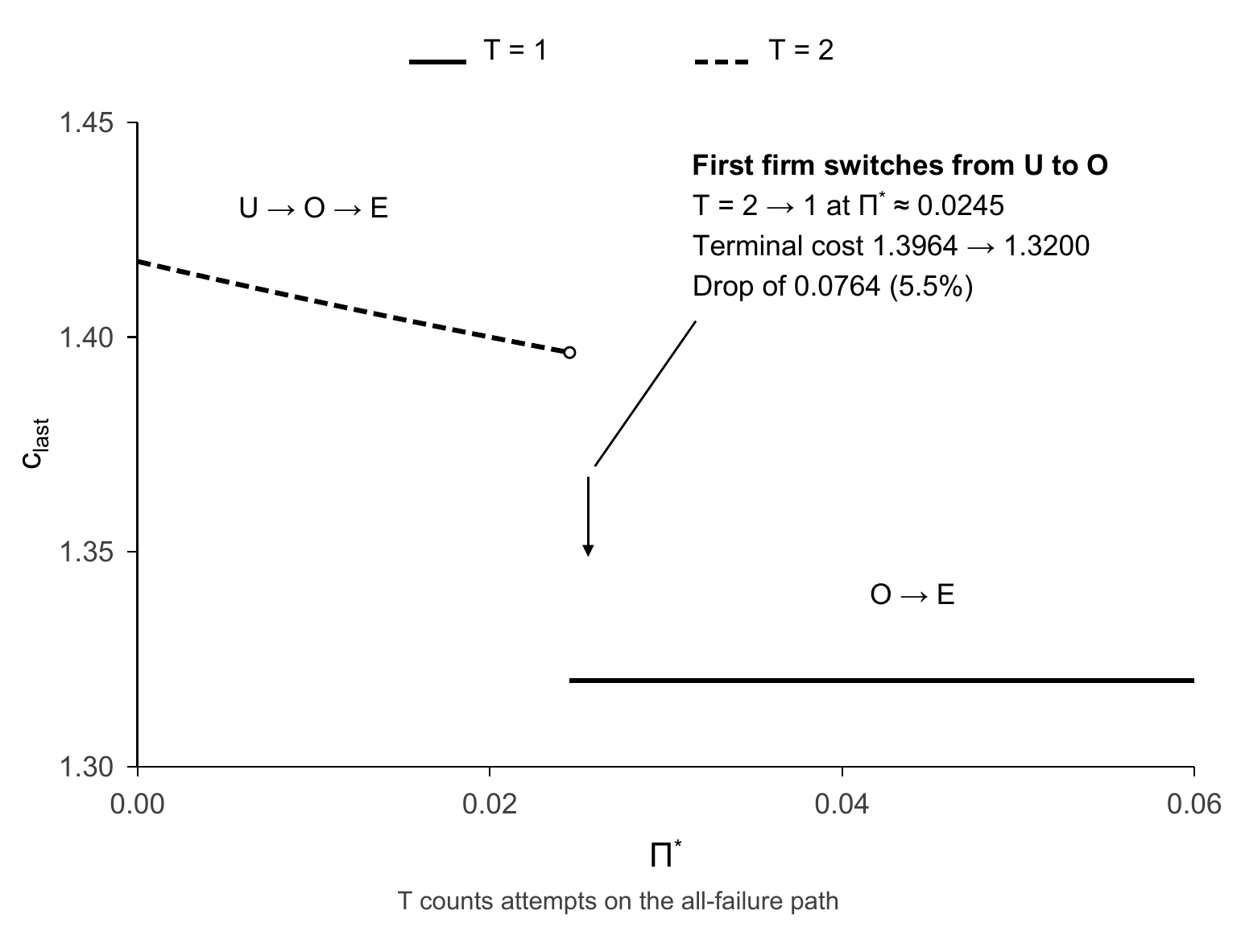}
    \caption{Terminal R\&D investment as $\Pi^\ast$ varies, with $\lambda=1$, $\Pi_1=2.65$, and $\Pi_2=1.32$. $T$ counts attempts along the all-failure path; solid and dashed lines indicate one and two attempts, respectively. The regime labels denote undershooting ($U$), overshooting ($O$), full appropriation ($F$), and exit ($E$).}
    \label{fig:innoreward}
\end{figure}

Figure~\ref{fig:innoreward} illustrates the effects in one numerical example, for $\lambda=1$, $\Pi_1=2.65$, and $\Pi_2=1.32$. The central downward jump occurs near $\Pi^\ast=0.0245$. Below the cutoff, the first firm undershoots; its investment gradually increases as the innovation prize $\Pi^\ast$ increases; following failure, a second firm overshoots, and its investment gradually decreases in $\Pi^\ast$, the overall effect is a continuous decrease in $c_{\mathrm{last}}$ and the probability of eventual success. Above the cutoff, the first firm switches to overshooting and invests approximately $1.32$, but no further firm experiments if it fails. Although the first firm's investment rises sharply, the terminal investment falls from about $1.40$ to $1.32$, reducing the probability of eventual success from approximately $75.3\%$ to $73.3\%$. Appendix~\ref{subsec:numerical} provides further details of the example.

\subsection{Patent Breadth}

Patent protection is widely regarded as an instrument to promote innovation. Our model suggests a more subtle role. Patent protection can either strengthen or weaken incentives to innovate, depending on patent breadth and the size of the monopoly premium. 

We model patent policy as prohibiting a subsequent firm from taking approaches that are sufficiently close to those of its successful predecessor, as in \cite{callander2011searching} and \cite{callanderpatentbreadth}. Specifically, if the first breakthrough occurs at cost $c$, then a patent policy is indexed by its protection breadth $\omega$ such that the second entrant cannot choose within $(c-\omega,\,c+\omega)$. Approaches at either boundary are permitted. 

For simplicity, we assume $T=2$ and focus on a parameter region in which, in the absence of patent protection, the leader chooses an interior overshooting investment and the follower finds experimentation profitable after the leader's failure. Throughout this subsection, we maintain $\lambda\Pi_2>1$ and $\Pi_1>2\Pi_2$. The leader's investment in the no-patent benchmark is
\[
    c_1^*(0)=\frac{1}{\lambda}
    \ln\left(\lambda\Pi_1+\frac{\Pi_1}{\Pi_2}-1\right)<\Pi_1-\frac{1+\ln(\lambda\Pi_1)}{\lambda},
\]
which ensures that the follower finds experimentation strictly profitable if the leader fails at $c_1^*(0)$. As before, we measure overshooting and undershooting relative to the full-appropriation investment $c^{FA}=\log(\lambda\Pi_1)/\lambda$.

\begin{prop}\label{proppatent}
Increasing patent breadth has a nonmonotonic effect on the leader’s experimentation investment. If $c_1(0)<\Pi_2/2$, there exist three cutoffs \(0<\omega_1<\omega_2<\omega_3\) such that
\[c_1(\omega)
\begin{cases}
=c_1(0),
&0\leq\omega<\omega_1,\\
<c_1(0),
&\omega_1<\omega<\omega_2, \text{ or } \omega>\omega_3\\
>c_1(0),
&\omega_2<\omega<\omega_3. 
\end{cases}
\]
Investment drops discontinuously at \(\omega_1\) and equals \(c_1(0)\) at \(\omega_2\) and \(\omega_3\). If instead $c_1(0)\geq\Pi_2/2$, then $c_1(\omega)\leq c_1(0)$ for all $\omega\geq0$: patent protection never raises investment above the no-patent level. In both cases, sufficiently broad patents yield \(c_1(\omega)=c^{FA}\).
\end{prop}

\begin{figure}[htbp]
    \centering
    \includegraphics[width=0.95\textwidth]
        {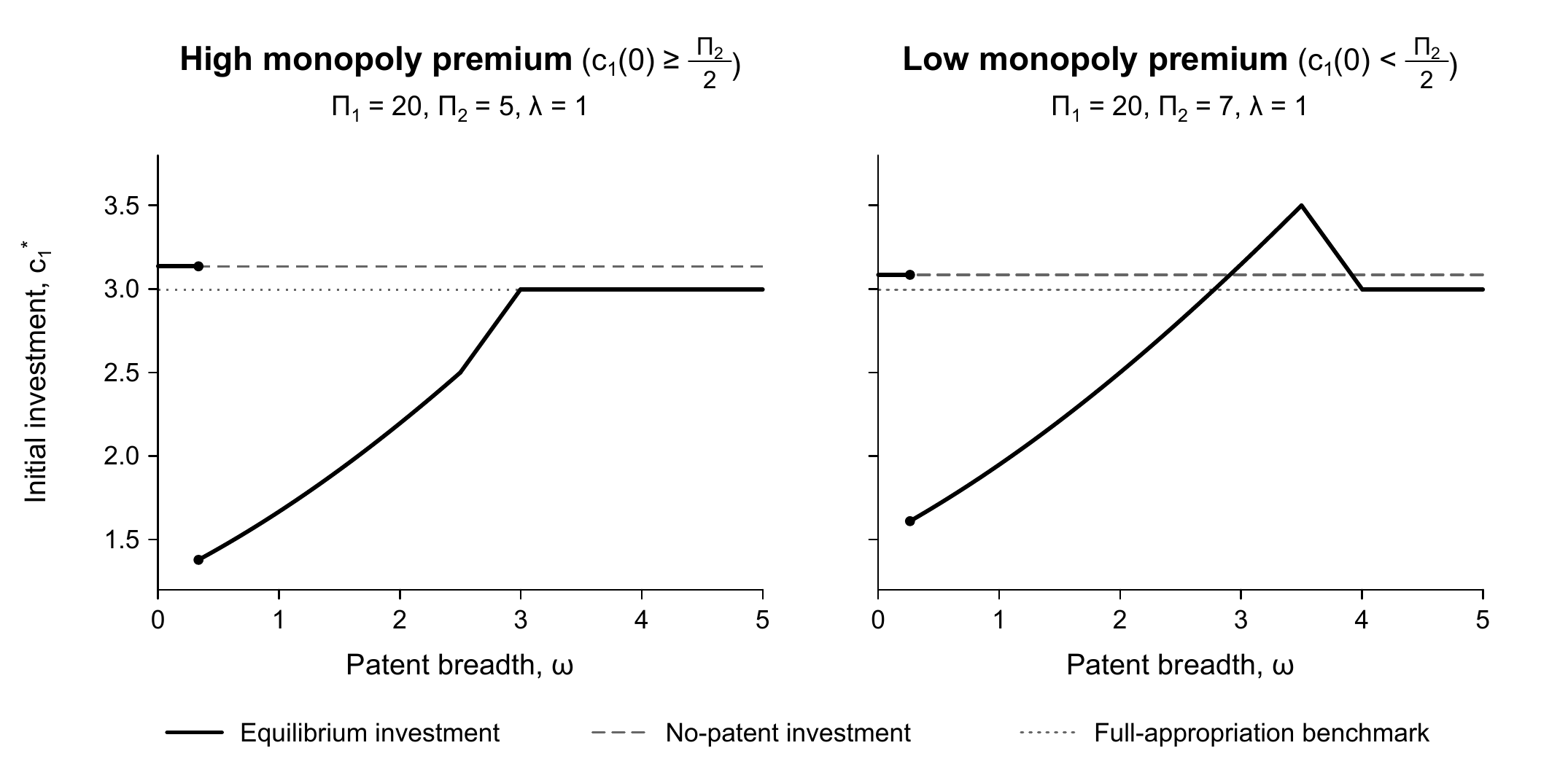}
    \caption{Patent breadth and equilibrium investment in the two-firm model.}
    \label{fig:patent}
\end{figure}

Figure \ref{fig:patent} illustrates the mechanism. Following the leader's success, the follower can circumvent the patent either by trying a cheaper, uncertain approach at or below $c_1-\omega$ or by adopting a more expensive, certainly feasible approach at or above $c_1+\omega$. Narrow patents leave the follower's preferred approach available and therefore leave the leader's investment unchanged. Once protection becomes effective, the leader can lower its investment to push the follower toward cheaper approaches with lower success probabilities. This strategic benefit causes investment to drop discontinuously below $c^{FA}$ in both panels.

Investment subsequently rises as the leader balances these two routes around the patent. Raising $c_1$ makes entry above the protected range more expensive, but also makes cheaper alternatives below it more attractive. Eventually, protection is broad enough to deter entry altogether. In the left panel, investment rises to $c^{FA}$ and stays there. In the right panel, deterring entry initially requires investment above $c^{FA}$; broader protection then allows the leader to reduce investment while maintaining deterrence, until it reaches $c^{FA}$.

The difference between the panels reflects the follower's return from entry. Holding $\Pi_1$ and $\lambda$ fixed, a higher $\Pi_2$ means a smaller monopoly premium and makes the follower more willing to pay for an expensive approach above the protected range. Deterring this entry can therefore require higher investment. At the same time, the smaller monopoly premium reduces the leader's strategic investment in the no-patent benchmark. Investment can consequently exceed $c_1(0)$ for intermediate patent breadths, as in the right panel, whereas it remains below that benchmark in the left panel.

Under our maintained assumptions, the follower continues to experiment after the leader's failure, choosing $c_1(\omega)+\Delta^{FA}$. Changes in the leader's investment therefore translate one-for-one into changes in the terminal investment along the all-failure path, and hence move the probability of eventual success in the same direction.

\section{Conclusion}

This paper studies how competition shapes sequential R\&D when successful experimentation guides future entrants. Firms choose an approach not only for its cost and probability of success, but also for the information its success would provide to competitors. An expensive proof of concept can make imitation unattractive while leaving cheaper alternatives uncertain, allowing the pioneer to preserve monopoly rents. These incentives change as failures accumulate. Experimentation can begin with increments below the full-appropriation benchmark and later move above it, even as establishing feasibility becomes more costly. Product-market profits determine whether this transition occurs or experimentation stops earlier.

Policy implications follow from these strategic responses. Rewarding the first success can induce a more expensive initial experiment yet eliminate subsequent attempts, reducing the range of thresholds explored and the probability of an eventual breakthrough. Patent protection also changes both the leader's investment and the follower's options, producing a nonmonotonic investment response to patent breadth. Policies intended to promote innovation therefore need to account for how they reshape the sequence of experimentation and the competitive consequences of success.

\begin{singlespace}
\setlength{\bibsep}{4.0pt}
\bibliographystyle{aea}
\bibliography{reference}

@article{chen2025peer,
  title={Peer Learning, Enforcement, and Reputation},
  author={Chen, Yi and Du, Kai and Stocken, Phillip and Wang, Zhe},
  journal={The RAND Journal of Economics},
  volume={57},
  number={3},
  pages={648--662},
  year={2026},
  doi={10.1111/1756-2171.70067}
}

@article{kim2023strategic,
  title={Strategic Concealment in Innovation Races},
  author={Kim, Yonggyun and Poggi, Francisco},
  journal={Available at SSRN 4638677},
  year={2023}
}

@article{akcigit2016role,
  title={The role of information in innovation and competition},
  author={Akcigit, Ufuk and Liu, Qingmin},
  journal={Journal of the European Economic Association},
  volume={14},
  number={4},
  pages={828--870},
  year={2016},
  publisher={Oxford University Press}
}

@article{chen2020revision,
  title={A revision game of experimentation on a common threshold},
  author={Chen, Yi},
  journal={Journal of Economic Theory},
  volume={186},
  pages={104997},
  year={2020},
  publisher={Elsevier}
}

@article{jovanovic1990long,
  title={Long waves and short waves: Growth through intensive and extensive search},
  author={Jovanovic, Boyan and Rob, Rafael},
  journal={Econometrica: Journal of the Econometric Society},
  volume={58},
  number={6},
  pages={1391--1409},
  year={1990},
  publisher={JSTOR}
}

@article{carnehl2025quest,
  title={A quest for knowledge},
  author={Carnehl, Christoph and Schneider, Johannes},
  journal={Econometrica},
  volume={93},
  number={2},
  pages={623--659},
  year={2025},
  publisher={Wiley Online Library}
}

@article{awaya2021startups,
  title={Startups and upstarts: disadvantageous information in r\&d},
  author={Awaya, Yu and Krishna, Vijay},
  journal={Journal of Political Economy},
  volume={129},
  number={2},
  pages={534--569},
  year={2021},
  publisher={The University of Chicago Press Chicago, IL}
}

@article{callander2011searching,
  title={Searching and learning by trial and error},
  author={Callander, Steven},
  journal={American Economic Review},
  volume={101},
  number={6},
  pages={2277--2308},
  year={2011},
  publisher={American Economic Association}
}

@article{garfagnini2016social,
  title={Social experimentation with interdependent and expanding technologies},
  author={Garfagnini, Umberto and Strulovici, Bruno},
  journal={Review of Economic Studies},
  volume={83},
  number={4},
  pages={1579--1613},
  year={2016},
  publisher={Oxford University Press}
}

@article{callander2022novelty,
  title={The novelty of innovation: Competition, disruption, and antitrust policy},
  author={Callander, Steven and Matouschek, Niko},
  journal={Management Science},
  volume={68},
  number={1},
  pages={37--51},
  year={2022},
  publisher={INFORMS}
}

@article{callanderinnovation,
  title={Innovation and Competition on a Rugged Technological Landscape},
  author={Callander, Steven and Lambert, Nicolas S and Matouschek, Niko},
  journal={American Economic Journal: Microeconomics},
      year={2026}
}

@article{callanderpatentbreadth,
  title={Patent Breadth and the Novelty of Follow-On Innovation},
  author={Callander, Steven and Lambert, Nicolas S and Matouschek, Niko},
  journal={Working paper},
      year={2026}
}

@article{chen2022information,
  title={Information disclosure in dynamic research contests},
  author={Chen, Bo and Chen, Bo and Knyazev, Dmitriy},
  journal={The RAND Journal of Economics},
  volume={53},
  number={1},
  pages={113--137},
  year={2022},
  publisher={Wiley Online Library}
}

@article{balke2024oil,
  title={The Shale Revolution and the Dynamics of the Oil Market},
  author={Balke, Nathan S. and Jin, Xin and Yücel, Mine},
  journal={The Economic Journal},
  volume={134},
  number={662},
  pages={2252--2289},
  year={2024},
}

@article{bolton1999ecma,
  title={Strategic Experimentation},
  author={Bolton, Patrick and Christopher Harris},
  journal={Econometrica},
  volume={67},
  number={2},
  pages={349--374},
  year={1999},
}

@article{chatterjee2024strategic,
  title={Strategic disclosure in research races},
  author={Chatterjee, Kalyan and Das, Kaustav and Dong, Miaomiao and Klein, Nicolas},
  journal={Available at SSRN 4803642},
  year={2024}
}

@article{callander2014preemptive,
  title={Preemptive Policy Experimentation},
  author={Callander, Steven and Hummel, Patrick},
  journal={Econometrica},
  volume={82},
  number={4},
  pages={1509--1528},
  year={2014},
  doi={10.3982/ECTA10616}
}

@techreport{bardhi2026recombinant,
  title={Recombinant Search},
  author={Bardhi, Arjada and Callander, Steven},
  institution={Centre for Economic Policy Research},
  type={CEPR Discussion Paper},
  number={21350},
  year={2026}
}

@article{bryan2017direction,
  title={The Direction of Innovation},
  author={Bryan, Kevin A. and Lemus, Jorge},
  journal={Journal of Economic Theory},
  volume={172},
  pages={247--272},
  year={2017},
  doi={10.1016/j.jet.2017.09.005}
}

@article{hopenhayn2021direction,
  title={On the Direction of Innovation},
  author={Hopenhayn, Hugo and Squintani, Francesco},
  journal={Journal of Political Economy},
  volume={129},
  number={7},
  pages={1991--2022},
  year={2021},
  doi={10.1086/714093}
}

@article{urgun2025contiguous,
  title={Contiguous Search: Exploration and Ambition on Uncharted Terrain},
  author={Urgun, Can and Yariv, Leeat},
  journal={Journal of Political Economy},
  volume={133},
  number={2},
  pages={522--567},
  year={2025},
  doi={10.1086/732889}
}

@article{cetemen2023collective,
  title={Collective progress: Dynamics of exit waves},
  author={Cetemen, Doruk and Urgun, Can and Yariv, Leeat},
  journal={Journal of Political Economy},
  volume={131},
  number={9},
  pages={2402--2450},
  year={2023},
  publisher={The University of Chicago Press, Chicago, IL}
}

@article{keller2010strategic,
  title={Strategic Experimentation with {Poisson} Bandits},
  author={Keller, Godfrey and Rady, Sven},
  journal={Theoretical Economics},
  volume={5},
  number={2},
  pages={275--311},
  year={2010},
  doi={10.3982/TE595}
}

@article{taylor1995digging,
  title={Digging for golden carrots: An analysis of research tournaments},
  author={Taylor, Curtis R},
  journal={The American Economic Review},
  volume={85},
  number={4},
  pages={872--890},
  year={1995},
  publisher={JSTOR}
}

@article{che2003optimal,
  title={Optimal design of research contests},
  author={Che, Yeon-Koo and Gale, Ian},
  journal={American Economic Review},
  volume={93},
  number={3},
  pages={646--671},
  year={2003},
  publisher={American Economic Association}
}

@unpublished{gori2026recombinant,
  author = {Gori, Dario and Khounsari, Kourosh},
  title  = {Recombinant R\&D: Optimal Search over Correlated Technologies},
  year   = {2026},
  note   = {Working Paper, Toulouse School of Economics},
  url    = {https://dariogori.com/assets/papers/dario-gori-jmp.pdf}
}

@article{halac2017contests,
  title={Contests for experimentation},
  author={Halac, Marina and Kartik, Navin and Liu, Qingmin},
  journal={Journal of Political Economy},
  volume={125},
  number={5},
  pages={1523--1569},
  year={2017},
  publisher={University of Chicago Press, Chicago, IL}
}
\end{singlespace}

\clearpage
\appendix

\begin{center}
{\LARGE\bfseries Appendix\par}
\end{center}

\section{Proofs for the Two-Firm Model}\label{sec:appendix}
\subsection{Proof of Proposition \ref{prop:strategic-leader}}\label{subsec:appendix A1}

\begin{proof}
We first identify the possible optimal investments from the follower’s response, then com-
pare their payoffs to obtain the cutoffs in $\Pi_2$. By \eqref{follower}, the leader's expected net payoff is
\[
V_1(c_1)=
\begin{cases}
\Pi_2(1-e^{-\lambda c_1})-c_1,
&0\le c_1\le\lambda^{-1}\ln(1+\lambda\Pi_2),\\[3pt]
\left(\Pi_1+\dfrac{\Pi_1-\Pi_2}{\lambda\Pi_2}\right)
(1-e^{-\lambda c_1})-(\Pi_1-\Pi_2)-c_1,
&\lambda^{-1}\ln(1+\lambda\Pi_2)<c_1<c^E,\\[3pt]
\Pi_1(1-e^{-\lambda c_1})-c_1,
&c_1\ge c^E,
\end{cases}
\]
where $c^E=-\lambda^{-1}\ln(1-\lambda\Pi_2)$ if
$\lambda\Pi_2<1$, and $c^E=+\infty$ otherwise.
The three pieces correspond to imitation, interior experimentation,
and exit by the follower. We call $c_1=\lambda^{-1}\ln(1+\lambda\Pi_2)$ the ``imitation boundary'', as the follower switches from imitation to cost-reducing experimentation; we call $c^E$ the ``deterrence boundary'', accordingly. The payoff is continuous at these boundaries
and strictly concave within each piece.

The solutions to the FOCs are, respectively,
\[
\frac{\ln(\lambda\Pi_2)}{\lambda},\qquad
\frac1\lambda\ln\left(\lambda\Pi_1+\frac{\Pi_1}{\Pi_2}-1\right),
\qquad c^{FA}.
\]
The duopoly-accommodation candidate, $\ln(\lambda\Pi_2)/\lambda$, is positive only if \(\lambda\Pi_2>1\). At the imitation boundary $c_1=\lambda^{-1}\ln(1+\lambda\Pi_2)$, the left derivative is $-1/(1+\lambda\Pi_2)<0$, so this boundary cannot be a
local maximum. If $\lambda\Pi_2<1$, duopoly accommodation yields no positive payoff. Comparing interior experimentation with deterrence, the boundary choice $c^E$ is optimal if and only if
\[
\lambda\Pi_1(1-\lambda\Pi_2)
\le1\le
\left(\lambda\Pi_1+\frac{\Pi_1}{\Pi_2}-1\right)(1-\lambda\Pi_2).
\]
The two equalities give $\underline\Pi_2^-$ and
$\underline\Pi_2^+$ in the proposition. Consequently, the payoff-maximizing investment among the full- and partial-deterrence regimes is $c^{FA}$ for $\Pi_2\le\underline\Pi_2^-$,
$c^E$ for $\underline\Pi_2^-<\Pi_2<\underline\Pi_2^+$, and the
interior strategic investment for $\Pi_2>\underline\Pi_2^+$, provided that this investment induces interior experimentation by the follower.

It remains to compare interior experimentation with accommodation
and exit. For $\Pi_2>1/\lambda$, the difference between their
optimized payoffs is
\[
D(\Pi_2)
=\frac1\lambda
\left[
\frac{\Pi_1}{\Pi_2}-1
-\ln\left(
\frac{\lambda\Pi_1+\Pi_1/\Pi_2-1}{\lambda\Pi_2}
\right)
\right].
\]
Its derivative is
\[
D'(\Pi_2)=
\frac{(\lambda\Pi_1-1)\Pi_2^2
+\Pi_1(3-\lambda\Pi_1)\Pi_2-\Pi_1^2}
{\lambda\Pi_2^3(\lambda\Pi_1+\Pi_1/\Pi_2-1)}.
\]
The numerator has exactly one positive root, since its leading
coefficient is positive and its constant term is negative.
Hence $D$ first decreases and then increases. Moreover,
\[
D(\Pi_1)=0,\qquad
D(1/\lambda)=
\Pi_1-\frac{1+\ln(2\lambda\Pi_1-1)}{\lambda}>0
\]
under $\lambda\Pi_1>\kappa$, while $D'(\Pi_1)>0$.
There is therefore a unique switch to accommodation at
$\overline\Pi_2\in(1/\lambda,\Pi_1)$.
Note that if the leader’s interior investment choice were to reach the imitation boundary, its payoff would already be strictly below the optimal accommodation payoff. The switch to accommodation therefore occurs before that boundary is reached.

We next verify that exit does not replace any of these investment choices. For $\Pi_2\le1/\lambda$, differentiation shows that the leader’s maximized payoff from full or partial deterrence is weakly decreasing
in $\Pi_2$ and hence bounded below by its payoff at $\Pi_2=1/\lambda$, which is strictly positive when $\lambda\Pi_1>\kappa$. For $\Pi_2>1/\lambda$, accommodation itself
yields a positive payoff. Exit therefore never dominates when
$\lambda\Pi_1>\kappa$. Finally,
\[
\lambda\Pi_1+\frac{\Pi_1}{\Pi_2}-1>\lambda\Pi_1,
\qquad
\ln(\lambda\Pi_2)<\ln(\lambda\Pi_1).
\]
Also, $c^E>c^{FA}
\Leftrightarrow
\Pi_2>\frac1\lambda-\frac1{\lambda^2\Pi_1}
=\underline\Pi_2^-$. At $\overline\Pi_2$, both investments
maximize profit; the displayed strategy selects accommodation.
\end{proof}

\section{Proofs for the Infinite-Horizon Model}\label{sec:appendix2}

\subsection{Proof of Lemma \ref{lem:finite_cost_reduction}}\label{subsec:proof-finite-method}

\begin{proof}
Strict concavity of the entrant's experimentation payoff gives
\eqref{failure_cut}. Hence successive failure frontiers satisfy
\[
e^{-\lambda(\underline c^{t+n+1}-\underline c^{t+n})}
=
\frac{1-e^{-\lambda(\bar c-\underline c^{t+n})}}
{\lambda\Pi_2}.
\]
Each interior experiment strictly raises the failure frontier.
As the frontier rises, the right-hand side strictly decreases, so
\[
\underline c^{t+n+2}-\underline c^{t+n+1}
>
\underline c^{t+n+1}-\underline c^{t+n}>0.
\]
Thus, after the first interior experiment, every further failed
experiment raises the frontier by at least the strictly positive
first increment. Infinitely many such advances cannot fit below
$\bar c$.

At the first time when interior experimentation no longer yields a strictly higher payoff than both imitation and exit, the entrant imitates if
$\Pi_2-\bar c>0$ and otherwise exits. By strict concavity, interior experimentation and imitation cannot both be optimal; otherwise, an investment between the two would yield a strictly higher payoff. If the entrant exits, 
all subsequent entrants also exit.
This proves both claims and the stopping rule in
\eqref{cutoff-number}.
\end{proof}

\subsection{Proof of Lemma \ref{lem:p-comparative-statics}}

\begin{proof}
The probability is one if imitation is profitable and zero if the next firm exits. Consider a region of the \((\underline c,\bar c)\) state space where the all-failure continuation consists of exactly \(n^*\ge1\) interior experiments followed by permanent exit, and set $\underline c_0=\underline c$.
Iterating \eqref{failure_cut} gives
\[
e^{-\lambda\underline c_{n^*}}
=(\lambda\Pi_2)^{-n^*}e^{-\lambda\underline c}
-e^{-\lambda\bar c}
\sum_{j=1}^{n^*}(\lambda\Pi_2)^{-j}.
\]
The conditional failure probabilities telescope, giving
\[
p(\underline c,\bar c)
=1-(\lambda\Pi_2)^{-n^*}
+\frac{\displaystyle\sum_{j=0}^{n^*-1}(\lambda\Pi_2)^{-j}}
{e^{\lambda(\bar c-\underline c)}-1}.
\]
Since $n^*$ is constant within this region,
\begin{align*}
\frac{\partial p}{\partial\underline c}
=
\frac{\lambda e^{\lambda(\bar c-\underline c)}
\displaystyle\sum_{j=0}^{n^*-1}(\lambda\Pi_2)^{-j}}
{(e^{\lambda(\bar c-\underline c)}-1)^2}>0,\qquad
\frac{\partial p}{\partial\bar c}
=
-\frac{\lambda e^{\lambda(\bar c-\underline c)}
\displaystyle\sum_{j=0}^{n^*-1}(\lambda\Pi_2)^{-j}}
{(e^{\lambda(\bar c-\underline c)}-1)^2}<0.
\end{align*}
\end{proof}

\subsection{Existence of a Proof-of-Concept Optimum}\label{subsec:entry-regularity}

During the method-optimization phase, the entrant's investment payoff is
strictly concave in its investment and continuous in $c$, $\underline c$, and $\bar c$. The
positive optimal investment is consequently continuous whenever
participation remains strict. This remains true when the optimal choice changes between interior experimentation and imitation. 
If the maximum payoff from investing is non-positive, the entrant exits under our tie-breaking rule.

To study the continuity of the eventual entry probability, we also need to bound the number of experiments when the frontiers vary slightly. For an optimal interior investment $c=\underline c+\Delta$, the first-order condition gives the
optimized net payoff
\[
\frac{e^{\lambda\Delta}-1}{\lambda}-\underline c-\Delta.
\]
This inequality bounds $\Delta$ away from zero when
$\underline c\ge\epsilon>0$. Therefore, the search interval has bounded length $\overline c- \underline c$, and each failed interior experiment raises the failure frontier by at least a fixed positive amount. So the number of experiments has a common finite upper bound.

At a state with immediate exit, $p(\underline c,\bar c)=0$ and $p$ is lower semicontinuous at that state. If imitation is strictly profitable, then $\bar c<\Pi_2$ and $p=1$ throughout a neighborhood, so $p$ is continuous there. 
Now consider a state where the current entrant undertakes a strictly profitable interior experiment at $c$. Entry occurs either through the current experiment or, following its failure, through a later experiment. Hence,
\[
p(\underline c,\bar c)
=
\frac{e^{-\lambda\underline c}-e^{-\lambda c}}
     {e^{-\lambda\underline c}-e^{-\lambda\bar c}}
+
\frac{e^{-\lambda c}-e^{-\lambda\bar c}}
     {e^{-\lambda\underline c}-e^{-\lambda\bar c}}
\,p(c,\bar c).
\]
The entrant’s investment payoff is strictly concave in $c$ and continuous in $(c;\underline c,\bar c)$. Hence, whenever investing is strictly profitable, the optimal investment is unique and varies continuously with $(\underline c,\bar c)$. If the continuation probability $p(c,\bar c)$ is lower semicontinuous in its two frontiers, the expression above is therefore lower semicontinuous in $(\underline c,\bar c)$.
As the number of experiments is finite, we can apply this argument by backward induction, starting from the states where experimentation stops. Thus, $p(\underline c,\bar c)$ is lower semicontinuous. This includes $\bar c=\Pi_2$, where
zero-profit imitation is excluded by the tie-breaking rule.

The proof-of-concept payoff is decreasing in $p$ and is thus upper
semicontinuous in the chosen investment. Investments $c\ge\Pi_1$
cannot yield a positive net payoff. At $\underline c>0$, the
investment payoff converges to $-\underline c$ as
$c\downarrow\underline c$; at $\underline c=0$, it converges
to the exit payoff zero. Including exit therefore yields a compact
maximization problem whenever positive experimentation is possible, so an optimal decision exists.

\subsection{Proof of Lemma \ref{lem:finite_proof_of_concept}}\label{subsec:proof-finite-poc}

\begin{proof}
Successful experimentation yields at most $\Pi_1$, so every firm
exits once the failure frontier reaches $\Pi_1$. Suppose a first
experiment fails at a strictly positive investment $\epsilon$.
At any later frontier $\underline c\ge\epsilon$, a profitable increment
$\Delta$ must satisfy
\[
0<(1-e^{-\lambda\Delta})\Pi_1-\underline c-\Delta
\le\lambda\Pi_1\Delta-\epsilon.
\]
Thus each further failed experiment raises the frontier by more
than $\epsilon/(\lambda\Pi_1)$. Only finitely many such increments
can occur before experimentation becomes unprofitable.
\end{proof}

\subsection{Proof of Proposition \ref{prop:infinite-leader}}

\begin{proof}
The firm's expected net payoff from an increment $\Delta$ is
$G(\underline c,\Delta)-\underline c$, where
\[
G(\underline c,\Delta)
=(1-e^{-\lambda\Delta})
\left[\Pi_1-(\Pi_1-\Pi_2)
p(\underline c,\underline c+\Delta)\right]-\Delta.
\]
If success leads to eventual duopoly with probability one, the firm's
net payoff is $\Pi_2(1-e^{-\lambda\Delta})-\underline c-\Delta$.
The optimal accommodation increment and its net payoff are
\[
\Delta^D=\frac{\ln(\lambda\Pi_2)}{\lambda}<\Delta^{FA},
\qquad
V_D(\underline c)=\Pi_2-\frac{1+\ln(\lambda\Pi_2)}{\lambda}-\underline c.
\]
This choice is profitable only if $\lambda\Pi_2>1$ and
$V_D(\underline c)>0$.

Next, to rule out undershooting with $0 < p < 1$, we examine $G$ both within intervals with a fixed
number of post-success attempts and at participation boundaries.
Suppose that the all-failure continuation after success consists
of $n\ge1$ interior experiments followed by exit. Holding $n$
fixed, the formula for $p$ in Lemma~\ref{lem:p-comparative-statics} gives
\[
\frac{\partial G}{\partial\Delta}
=
\lambda e^{-\lambda\Delta}
\left[\Pi_1+(\Pi_1-\Pi_2)
\sum_{j=1}^{n}(\lambda\Pi_2)^{-j}\right]-1.
\]
The term in brackets exceeds $\Pi_1$, so $G$ is strictly increasing
for $\Delta\le\Delta^{FA}$ on each interval with a fixed $n$.

Fix $\underline c\ge0$ and vary $\bar c=\underline c+\Delta$.
Suppose that the first $n-1$ followers experiment and fail.
Let $\underline c_0=\underline c$ and let $\underline c_j(\bar c)$
be the investment given by the interior FOC for follower $j$.
We evaluate follower $n$'s choice between experimenting and exiting. Iterating the FOC gives
\begin{align*}
e^{-\lambda\underline c_n}
&=(\lambda\Pi_2)^{-n}e^{-\lambda\underline c}
-e^{-\lambda\bar c}\sum_{j=1}^{n}(\lambda\Pi_2)^{-j},
\\
\frac{d\underline c_n}{d\bar c}
&=-e^{-\lambda(\bar c-\underline c_n)}
\sum_{j=1}^{n}(\lambda\Pi_2)^{-j}.
\end{align*}
Let $W_n(\bar c)$ denote follower $n$'s net payoff from this
FOC investment, before comparison with exit. Then
\[
W_n(\bar c)
=\Pi_2-\frac1\lambda
+\frac{e^{-\lambda(\bar c-\underline c_n)}}{\lambda}
-\underline c_n.
\]
Consider an interior participation boundary $\bar c_0>\Pi_2$ at which
$W_n(\bar c_0)=0$ and
$\underline c_{n-1}<\underline c_n<\bar c_0$.
All costs below are evaluated at $\bar c_0$.
The zero-profit condition and the iterated FOC give
\[
\lambda(\underline c_n-\underline c)
=\ln\left[
1+\lambda\underline c_n
\sum_{j=0}^{n-1}(\lambda\Pi_2)^j
\right].
\]
Since $\underline c\ge0$, the left-hand side is at most
$\lambda\underline c_n$. Using $\ln(1+t)>t/(1+t)$ for $t>0$
therefore yields
\[
(1-\lambda\underline c_n)
\sum_{j=0}^{n-1}(\lambda\Pi_2)^j<1.
\]
Differentiating the payoff, including the movement of
$\underline c_n$, now gives
\[
W_n'(\bar c_0)
=\frac{e^{-\lambda(\bar c_0-\underline c_n)}}{(\lambda\Pi_2)^n}
\left[
(1-\lambda\underline c_n)
\sum_{j=0}^{n-1}(\lambda\Pi_2)^j-1
\right]<0.
\]
Hence an interior participation boundary can only be crossed from entry
to exit as $\bar c$ rises. 

We also consider cases where the follower's FOC investment reaches
an endpoint of its feasible investment interval
$(\underline c_{n-1},\bar c]$.
At $\bar c=\Pi_2$, imitation profit $\Pi_2-\bar c$ crosses zero
with derivative $-1$; the same derivative applies when the FOC
investment coincides with imitation.
For $\bar c>\Pi_2$, the upper-endpoint payoff is strictly negative,
while the limiting payoff at the lower endpoint is
$-\underline c_{n-1}\le0$.
The latter equals zero only when $n=1$ and $\underline c=0$.
In this case, the first follower's optimized investment payoff is
nonincreasing in $\bar c$, so exit persists.
If the FOC investment moves from an endpoint into the interior
with a negative net payoff, the follower still exits.
Entry could become profitable only if this payoff subsequently
rose through zero as $\bar c$ increased, which is ruled out
by $W_n'(\bar c_0)<0$.

Consequently, for $\bar c \geq \Pi_2$, the number of post-success attempts cannot rise in $\overline c$. For $\bar c<\Pi_2$, profitable imitation guarantees $p=1$, regardless of how many interior experiments precede it. Thus, the probability $p$ jumps weakly downward, and
$G$ jumps weakly upward and agrees with its right-hand limit.
Together with the positive derivative on each fixed-count interval,
this rules out an optimum with $\Delta<\Delta^{FA}$ and $0<p<1$. At $\Delta=\Delta^{FA}$, partial entry yields a positive right-hand
derivative. Under full deterrence, the payoff is strictly increasing
below $\Delta^{FA}$. Hence a strictly profitable optimum must be
accommodation at $\Delta^D$, overshooting $\Delta>\Delta^{FA}$, or full appropriation $\Delta=\Delta^{FA}$
with full deterrence.

\paragraph{Full appropriation and exit.}
We use the full-appropriation payoff as an upper bound to locate
exit. Since the firm’s product-market profit following success cannot exceed $\Pi_1$,
\begin{align*}
G(\underline c,\Delta)-\underline c
\le\Pi_1(1-e^{-\lambda\Delta})-\Delta-\underline c\le\underline c_I-\underline c,
\qquad
\underline c_I=\Pi_1-\frac{1+\ln(\lambda\Pi_1)}{\lambda}.
\end{align*}
Thus exit is optimal for $\underline c\ge\underline c_I$.
For a success at the full-appropriation increment, shifting both
frontiers by $\underline c$ gives
\[
W(\underline c,\underline c+\Delta^{FA})
=\max\{0,W(0,\Delta^{FA})-\underline c\}.
\]
Success at this increment therefore deters all followers when
$\underline c\ge W(0,\Delta^{FA})$. If also
$\underline c<\underline c_I$, full appropriation achieves the upper
bound and is uniquely optimal. When
$\underline c<W(0,\Delta^{FA})$, full appropriation is not optimal:
a smaller increment raises profit under accommodation, while a larger
increment raises profit when subsequent entry has strictly positive probability . Setting
\[
\underline c_M
=\min\{\underline c_I,W(0,\Delta^{FA})\}
\]
therefore gives the profitable full-appropriation interval
$[\underline c_M,\underline c_I)$, possibly empty.

\paragraph{The undershooting cutoff.}
It remains to show that once accommodation ceases to be optimal,
it cannot become optimal again as $\underline c$ rises. If $\lambda\Pi_2\le1$, profitable accommodation is impossible,
so set $\underline c_U=0$. Now suppose $\lambda\Pi_2>1$.
To compare accommodation with overshooting as $\underline c$ rises,
hold $\Delta$ fixed and shift both post-success frontiers upward.
For every $\epsilon>0$ and $c\in(\underline c,\bar c]$,
\begin{align*}
&\Pi_2
\frac{e^{-\lambda(\underline c+\epsilon)}
-e^{-\lambda(c+\epsilon)}}
{e^{-\lambda(\underline c+\epsilon)}
-e^{-\lambda(\bar c+\epsilon)}}-(c+\epsilon)=
\Pi_2\frac{e^{-\lambda\underline c}-e^{-\lambda c}}
{e^{-\lambda\underline c}-e^{-\lambda\bar c}}-c-\epsilon.
\end{align*}
Raising both frontiers and an investment by $\epsilon$ leaves its
success probability unchanged and reduces its net payoff by
$\epsilon$. Hence, whenever the firm still enters, its optimal
investment also rises by $\epsilon$, and
\[
W(\underline c+\epsilon,\bar c+\epsilon)
=\max\{0,W(\underline c,\bar c)-\epsilon\}.
\]
This relation holds after every failure. Starting from the higher
frontiers therefore shifts each subsequent attempt by $\epsilon$
until entry ceases, which can occur earlier.

Let $N$ count attempts on the all-failure continuation from
$(\underline c,\bar c)$, including imitation when it occurs, and let
$\underline c_n$ denote their successive costs, with
$\underline c_0=\underline c$. Set $N=0$ under immediate exit.
If the window $(\underline c+\epsilon,\bar c+\epsilon)$ generates
$N^\epsilon$ attempts, then
\[
N^\epsilon\le N,\qquad
\underline c_n^\epsilon=\underline c_n+\epsilon
\quad(0\le n\le N^\epsilon).
\]
Success occurs exactly when the threshold does not exceed the last
attempted investment. Therefore,
\begin{align*}
&p(\underline c+\epsilon,\bar c+\epsilon) = \frac{e^{-\lambda\underline c}
-e^{-\lambda\underline c_{N^\epsilon}}}
{e^{-\lambda\underline c}-e^{-\lambda\bar c}}
\le
\frac{e^{-\lambda\underline c}
-e^{-\lambda\underline c_N}}
{e^{-\lambda\underline c}-e^{-\lambda\bar c}}
=p(\underline c,\bar c).
\end{align*}
Setting $\bar c=\underline c+\Delta$ gives
\begin{align*}
&G(\underline c+\epsilon,\Delta)-G(\underline c,\Delta)=(1-e^{-\lambda\Delta})(\Pi_1-\Pi_2)
\left[p(\underline c,\underline c+\Delta)
-p(\underline c+\epsilon,\underline c+\epsilon+\Delta)\right]
\ge0.
\end{align*}

Now we are ready to compare the payoff from overshooting and accommodation. Define
\[
V_O(\underline c)
=\sup_{\Delta>\Delta^{FA}}G(\underline c,\Delta)-\underline c.
\]
For each fixed increment, $G$ weakly increases with the failure
frontier. Since $V_D(\underline c)=\Pi_2-\frac{1+\ln(\lambda\Pi_2)}{\lambda}-\underline c$, $V_D(\underline c+\epsilon)=V_D(\underline c)-\epsilon$, then we have
\begin{align*}
& V_O(\underline c+\epsilon) - V_O(\underline c) = \sup_{\Delta>\Delta^{FA}}G(\underline c+\epsilon,\Delta)- \sup_{\Delta>\Delta^{FA}}G(\underline c,\Delta) - \epsilon \ge - \epsilon \\
\Rightarrow & V_O(\underline c+\epsilon)-V_D(\underline c+\epsilon) \ge V_O(\underline c)-V_D(\underline c).
\end{align*}
Therefore, once accommodation loses to overshooting or exit, it cannot become
strictly optimal at a higher frontier. For
$\underline c<\underline c_M$, undershooting is selected when
\[
V_D(\underline c)>0
\quad\text{and}\quad
V_D(\underline c)>V_O(\underline c).
\]
These inequalities define an initial interval, possibly empty.
Let $\underline c_U$ be its upper endpoint, taking
$\underline c_U=0$ if the interval is empty.

Combining these results gives the ordering of the three cutoffs and the four equilibrium regions. Accommodation must end no later than $\underline c_M$, so
$0\le\underline c_U\le\underline c_M\le\underline c_I$.
Between $\underline c_U$ and $\underline c_M$, the firm either
overshoots or exits. The classification selects the larger investment
when distinct investments yield the same strictly positive maximum
payoff, and exit when the maximum payoff is zero.
\end{proof}

\subsection{Proof of Corollary \ref{coro:infinite-dynamics}}

\begin{proof}
Every failed positive experiment strictly raises the failure frontier. Proposition~\ref{prop:infinite-leader} therefore orders the investment regimes along an all-failure path. If exit occurs in the intermediate region, it leaves the state unchanged and all subsequent firms also exit. Lemma~\ref{lem:finite_proof_of_concept} ensures that the path ends after finitely many experiments. An experiment can cross an entire interval, so any investment regime may be skipped.
\end{proof}

\subsection{Equilibrium Paths across Monopoly Premium}\label{subsec:profit-paths}

\begin{figure}
    \centering
    \includegraphics[width=0.70\textwidth]
        {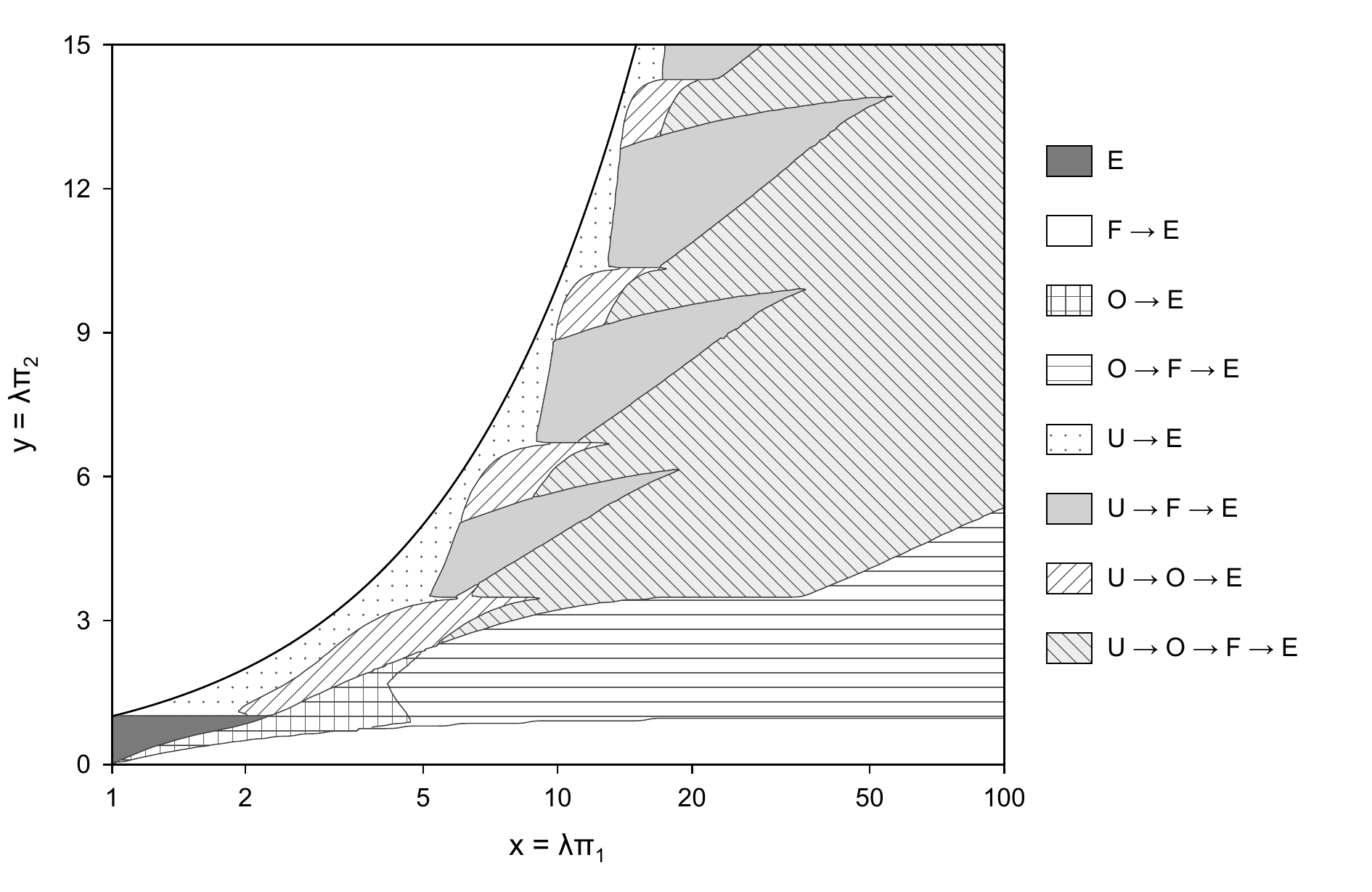}
    \caption{Equilibrium behavior types along the all-failure path.}
    \label{fig:full_path_equilibrium_regions}
\end{figure}

This subsection records the detailed equilibrium paths underlying the discussion of monopoly profit premia in the main text. Starting from $\underline c=0$, consider histories on which every experiment fails. Normalize the profit parameters as $x=\lambda\Pi_1$ and $y=\lambda\Pi_2$. The economically admissible domain is $x>1$ and $0<y<x$; points with $y\geq x$ are excluded. Figure~\ref{fig:full_path_equilibrium_regions} shows how the sequence of experimentation regimes varies across these profit combinations. The figure distinguishes eight paths. Here, $U$ denotes undershooting, $O$ overshooting, $F$ full appropriation, and $E$ exit. A regime can contain several consecutive attempts; the arrows record changes in the type of experimentation. The horizontal axis, $x=\lambda\pi_1$, is displayed on a
    logarithmic scale, while the vertical axis is
    $y=\lambda\pi_2$.

The different paths reflect both participation incentives and the discrete movements of the failure frontier. A failed experiment can move the frontier across an entire regime, explaining paths such as $U\to F\to E$. Alternatively, the participation constraint may bind before a later regime becomes reachable, producing paths such as $U\to E$ or $U\to O\to E$. Once a firm exits, the frontier stops changing and all subsequent firms also exit. Thus, the ordering in Corollary~\ref{coro:infinite-dynamics} restricts the sequence of regimes without requiring each regime to appear.

\begin{center}
\begin{tabular}{ll}
\hline
Path & Description \\
\hline
$E$ & No firm initiates experimentation. \\
$F\to E$ & Full appropriation from the outset. \\
$O\to E$ & Overshooting followed by exit. \\
$O\to F\to E$ & Overshooting followed by natural deterrence. \\
$U\to E$ & Accommodation until experimentation stops. \\
$U\to F\to E$ & Accommodation followed by natural deterrence. \\
$U\to O\to E$ & Accommodation followed by strategic overshooting. \\
$U\to O\to F\to E$ & All three experimentation regimes occur. \\
\hline
\end{tabular}
\end{center}

\section{Proofs in Policy and Innovation}\label{sec:policyproof}

\subsection{Proof of Proposition \ref{prop:innoprize}}

\begin{proof}
Choose monetary units in which \(\lambda=1\), retaining
the original notations for profit, prize, and investment. The result for
general \(\lambda\) follows by rescaling. Fix \(\Pi_1 > 1\).

We construct a set of parameters such that, on the all-failure equilibrium path, the first \(j\) firms accommodate eventual duopoly and the next firm fully deters entry after success. We then show that increasing the prize in nearby region lowers terminal investment \(c_{\mathrm{last}}\).
For an integer \(j\geq1\), \(r>0\), and \(0<\delta<1\), set
\begin{equation}
\Pi_2=1+r-\delta,
\qquad
\Pi^\ast_0=
\exp\!\left(\frac{r-\ln(1+r)}{j}\right)-\Pi_2.
\label{eq:family}
\end{equation}
Then the first \(j\) investments and the next firm's fully deterring
investment at this prize are
\begin{equation}
c_i^0=\frac{i}{j}\,[r-\ln(1+r)],\quad i=0,\ldots,j,
\qquad
c^D_0=r-\ln\delta.
\label{eq:baseline}
\end{equation}
Here \(c_0^0=0\), and \(c_i^0\) is the failure frontier after the first
\(i\) attempts fail. The parameter \(r\) will be the prospective
post-success challenger's zero-profit investment. The parameter \(\delta\) determines the gap between the minimum fully deterring investment and the prospective challenger’s zero-profit investment. Notice that
\[
0<c_j^0<r<\Pi_2,
\qquad
c^D_0-\Pi_2=\delta-1-\ln\delta>0.
\]

Following a success at \(c\), a challenger investing
\(r\in(\underline c,c)\) earns
\[
\Pi_2\frac{e^{-\underline c}-e^{-r}}
{e^{-\underline c}-e^{-c}}-r.
\]
This objective is strictly concave in \(r\). Its first-order and
zero-profit conditions yield
\begin{equation}
\underline c=r-\ln(1+r),
\qquad
c^D=r-\ln(1+r-\Pi_2),
\qquad 0<1+r-\Pi_2<1.
\label{eq:cD}
\end{equation}
These conditions give the parameterization
\eqref{eq:family}--\eqref{eq:baseline}. The next step is to
verify that the proposed investments are globally optimal.

To account for firms entering after the fully deterring investment
fails, define the full-appropriation entry cutoff and the number of
additional attempts from frontier \(c^D_0\) by
\begin{equation}
\begin{split}
\underline c_I(\Pi^\ast)
&=\Pi_1+\Pi^\ast-1-\ln(\Pi_1+\Pi^\ast),\\
m&=\max\left\{0,\left\lceil
\frac{\underline c_I(\Pi^\ast_0)-c^D_0}
{\ln(\Pi_1+\Pi^\ast_0)}
\right\rceil\right\}.
\end{split}
\label{eq:baselinecount}
\end{equation}
This count follows because a failure frontier above \(\Pi_2\) precludes
profitable post-success entry. Each subsequent proof-of-concept entrant
then chooses the increment \(\ln(\Pi_1+\Pi^\ast)\). Exit is selected when
the entry condition holds with equality.

The following lemma gives parameter choices for which the proposed
investments are profitable global optima. Its final inequality ensures
that the fall in the fully deterring investment outweighs the increase
in subsequent full-appropriation investments. We then use these
conditions to prove the proposition.

\begin{lemma}[Parameter selection]\label{lem:selection}
For every \(\Pi_1\geq1\), there exist \(j,r,\delta\) as above such that
\(0<\Pi_2<\Pi_1\), \(\Pi^\ast_0>0\), and the following conditions hold.
\begin{enumerate}[label=\roman*]
\item
For each \(i=1,\ldots,j\), at frontier \(c_{i-1}^0\), the payoff from
\(c_i^0\) is positive and exceeds the payoff from every investment
\(c\geq\Pi_2\) by a uniform positive margin.
\item
At frontier \(c_j^0\), the payoff from \(c^D_0\) is positive and exceeds
the payoff from every investment permitting post-success entry by a
uniform positive margin. In addition,
\[
\Pi_1+\Pi^\ast_0\leq\frac{1+r}{\delta}.
\]
\item
With \(m\) defined in \eqref{eq:baselinecount},
\begin{equation}
\frac{j(1+r)(1-\delta)}
{r\delta(\Pi_2+\Pi^\ast_0)}
>
\frac{m}{\Pi_1+\Pi^\ast_0}.
\label{eq:slopeseparation}
\end{equation}
\end{enumerate}
The payoff margins in (i) and (ii) can be established by strict
inequalities between continuous upper bounds on competing payoffs.
\end{lemma}

The proof of Lemma~\ref{lem:selection} uses separate constructions for different parameter ranges and we relegate it to online appendix \ref{subsec:onlinelemma}.

Apply Lemma~\ref{lem:selection}. We use conditions (i) and (ii) to
establish the equilibrium choices near the selected prize, then use
condition (iii) to show that terminal investment decreases while the
number of attempts remains fixed.

An investment below \(\Pi_2\) permits profitable imitation after success,
so eventual duopoly is certain. The accommodation objective is strictly
concave and has increment \(\ln(\Pi_2+\Pi^\ast)\). Equations
\eqref{eq:family}--\eqref{eq:baseline} and condition (i) therefore make
the first \(j\) choices strictly profitable global optima, which are undershooting.

After these firms fail, the frontier is
\(\underline c_j = c_j^0= r-\ln(1+r)\). By \eqref{eq:cD}, if the next firm succeeds at \(c^D_0\), a prospective challenger investing
\(r\) satisfies its first-order condition and earns zero profit, and $r$ is interior. At any lower success
cost \(c\geq\Pi_2\), the same \(r\) yields positive
profit; at \(c<\Pi_2\), imitation is profitable. Thus \(c^D_0\) is the
minimum investment that fully deters the challenger.

The first part of condition (ii) ensures that \(c^D_0\) yields a strictly higher payoff than any investment that allows entry after success.
For any investment \(c\) that fully deters entry after success, the firm's expected payoff is $(\Pi_1+\Pi^\ast_0)\bigl(1-e^{-(c-\underline c_j)}\bigr)-c$. 
This strictly concave payoff is maximized without the deterrence requirement at \(c=\underline c_j+\ln(\Pi_1+\Pi^\ast_0)\). 
By the second part of condition (ii) $\underline c_j + \ln(\Pi_1+\Pi^\ast_0) \leq \underline c_j+\ln[(1+r)/\delta] = c^D_0$. 
Thus the firm's payoff is weakly decreasing for \(c\geq c^D_0\), and \(c^D_0\) is optimal among all fully deterring investments.
In summary, condition (ii) establishes \(c^D_0\) as a profitable global optimum.

To obtain overshooting on an open prize interval, hold
\(\Pi_1,\Pi_2\) fixed and reduce the prize slightly from
\(\Pi^\ast_0\). The strict payoff bounds ensure that the first
\(j\) firms continue to accommodate, each choosing the increment
\(\ln(\Pi_2+\Pi^\ast)\).
With a slight abuse of notation, let \(r(\Pi^\ast)\) denote the
prospective challenger's zero-profit investment as the prize varies,
with \(r(\Pi^\ast_0)=r\).
After these firms fail, the frontier satisfies
\[
\underline c_j(\Pi^\ast)
=j\ln(\Pi_2+\Pi^\ast)
=r(\Pi^\ast)-\ln[1+r(\Pi^\ast)].
\]
Thus \(r(\Pi^\ast)\) strictly increases with \(\Pi^\ast\).
The investment increment needed for full deterrence,
\(\ln[(1+r)/(1+r-\Pi_2)]\), strictly decreases with \(r\)
and hence with \(\Pi^\ast\), whereas the full-appropriation
increment \(\ln(\Pi_1+\Pi^\ast)\) strictly increases with
\(\Pi^\ast\).
Together with the inequality in condition (ii), this implies that,
just below \(\Pi^\ast_0\), the minimum fully deterring investment
strictly exceeds the full-appropriation benchmark.
Its positive payoff and strict advantage over investments that
allow entry after success persist by continuity.
Hence the minimum fully deterring investment \(c^D(\Pi^\ast)\)
remains a profitable global optimum.

We next calculate how the minimum fully deterring investment changes
with $\Pi^\ast$. 
Differentiating \(j\ln(\Pi_2+\Pi^\ast)=r-\ln(1+r)\) with respect to \(\Pi^\ast\) gives
\(d r/d\Pi^\ast=j(1+r)/[r(\Pi_2+\Pi^\ast)]\).
Substituting this derivative into \eqref{eq:cD}, with \(\Pi_2\) fixed,
yields
\begin{equation}
\frac{d c^D}{d\Pi^\ast}
=
-\frac{j(1+r)(1-\delta)}
{r\delta(\Pi_2+\Pi^\ast)}<0,
\qquad \delta=1+r-\Pi_2.
\label{eq:cDderivative}
\end{equation}
Thus the minimum fully deterring investment strictly decreases as the
prize increases.

To determine the effect on terminal investment, we must also account
for firms entering after the failure at \(c^D(\Pi^\ast)\). Since
\(c^D(\Pi^\ast)>\Pi_2\), a subsequent firm that succeeds faces no
profitable entry: any challenger would have to invest more than
\(\Pi_2\). Each subsequent entrant therefore chooses the
full-appropriation increment \(\ln(\Pi_1+\Pi^\ast)\).
The entry cutoff \(\underline c_I(\Pi^\ast)\) determines their number
and hence terminal investment:
\begin{equation}
m(\Pi^\ast)=\max\left\{0,\left\lceil
\frac{\underline c_I(\Pi^\ast)-c^D(\Pi^\ast)}
{\ln(\Pi_1+\Pi^\ast)}
\right\rceil\right\},
\qquad
c_{\mathrm{last}}
=c^D+m(\Pi^\ast)\ln(\Pi_1+\Pi^\ast).
\label{eq:tail}
\end{equation}
Condition (iii) ensures that, if the number of additional attempts
remains equal to \(m\), the fall in \(c^D\) outweighs the increase in
their combined investment increments. At \(\Pi^\ast_0\), it gives
\begin{equation}
\left.\frac{d c^D}{d\Pi^\ast}\right|_{\Pi^\ast_0}
+\frac{m}{\Pi_1+\Pi^\ast_0}<0.
\label{eq:pointwisesign}
\end{equation}
We now show that \(m(\Pi^\ast)=m\) throughout an interval just below
\(\Pi^\ast_0\). If the ratio
\((\underline c_I(\Pi^\ast)-c^D(\Pi^\ast))/\ln(\Pi_1+\Pi^\ast)\)
in \eqref{eq:tail} is not a nonnegative integer at \(\Pi^\ast_0\),
continuity keeps the number of attempts unchanged for nearby prizes.
If the ratio instead equals a nonnegative integer \(m\), differentiating
that ratio at \(\Pi^\ast_0\) gives
\[
\frac{
1-\dfrac1{\Pi_1+\Pi^\ast_0}
-\left[
\left.\dfrac{d c^D}{d\Pi^\ast}\right|_{\Pi^\ast_0}
+\dfrac{m}{\Pi_1+\Pi^\ast_0}
\right]}
{\ln(\Pi_1+\Pi^\ast_0)}>0,
\]
where positivity follows from \eqref{eq:pointwisesign} and
\(\Pi_1+\Pi^\ast_0>1\). For a slightly lower prize, the ratio then
lies just below \(m\), so its ceiling is still \(m\).
Thus, in either case, the number of additional attempts remains \(m\)
on an open prize interval just below \(\Pi^\ast_0\).

On this interval, the equilibrium path is \(U^j\to O\to F^m\to E\),
with \(T=j+1+m\). We can shrink the interval so that the strict
inequality in \eqref{eq:pointwisesign} continues to hold. Since \(m\)
is constant in this region, differentiating terminal investment in
\eqref{eq:tail} yields
\[
\frac{d c_{\mathrm{last}}}{d\Pi^\ast}
=
-\frac{j(1+r)(1-\delta)}
{r\delta(\Pi_2+\Pi^\ast)}
+\frac{m}{\Pi_1+\Pi^\ast}<0.
\]

It is straightforward to extend the result to an open interval of \(\Pi_2\). Choose $\Pi^\ast$ in the interior of the interval just obtained. The firms that enter then earn strictly positive
payoffs, and the first firm that exits strictly prefers not to invest.
The strict payoff bounds in conditions (i) and (ii) also persist.
By continuity of these bounds, the participation payoffs, and the
investment derivatives, sufficiently small open intervals in
\(\Pi_2\) and \(\Pi^\ast\) preserve the sequence
\(U^j\to O\to F^m\to E\), the attempt count, and both derivative signs.

Lastly, we return to the original units by dividing profits, prizes, and
investments by \(\lambda\). This rescaling preserves the number of
attempts and the signs of the investment derivatives, proving the
proposition in the original units. The probability of at least one
success is \(1-e^{-\lambda c_{\mathrm{last}}}\), so its derivative is
\[
\frac{d}{d\Pi^\ast}(1-e^{-\lambda c_{\mathrm{last}}})
=\lambda e^{-\lambda c_{\mathrm{last}}}
\frac{d c_{\mathrm{last}}}{d\Pi^\ast}<0.
\]

\end{proof}

\subsection{Proof of Proposition \ref{proppatent}}

\begin{proof}
The maintained assumptions give $\lambda\Pi_2>1$ and
$\Pi_1>2\Pi_2$. Recall that
\[
c_1(0)=\frac1\lambda
\ln\left(\lambda\Pi_1+\frac{\Pi_1}{\Pi_2}-1\right)>c^{FA}.
\]
At zero profit, the follower exits; when the two routes around the patent
yield the same positive payoff, it selects the cheaper investment.

\paragraph{Follower's response.}
Following the leader's success, the follower's best investment
above the protected interval is $c_1+\omega$, yielding the net payoff
$\Pi_2-c_1-\omega$. When $c_1>\omega$, its best investment below
the protected interval is
\[
c_2^L(c_1,\omega)
=\min\left\{c_1-\omega,\
\frac1\lambda\ln\frac{\lambda\Pi_2}{1-e^{-\lambda c_1}}\right\}.
\]
If $c_1\le\omega$, no positive investment below the protected interval
is available.

When the follower chooses the same investment as without a patent,
the leader's payoff is $V_1(c_1)$, defined in the proof of
Proposition~\ref{prop:strategic-leader}. When the patent constrains
the follower to $c_1-\omega$, the leader's payoff is
\[
G_L(c_1,\omega)
=\Pi_2+
\left[(\Pi_1-\Pi_2)e^{\lambda\omega}-\Pi_1\right]
e^{-\lambda c_1}-c_1.
\]
For $0<\omega<\Pi_2/2$, the follower optimally chooses $c_1-\omega$
exactly when
\[
c^B(\omega)\le c_1
\le\frac1\lambda\ln(1+\lambda\Pi_2e^{\lambda\omega}),
\qquad
c^B(\omega)=\frac1\lambda
\ln\left(1+\frac{\Pi_2(e^{\lambda\omega}-1)}{2\omega}\right).
\]
At $c_1=c^B(\omega)$, the follower earns the same net payoff from
the two ways of bypassing the patent, and its success probability
when choosing $c_1-\omega$ is $1-2\omega/\Pi_2$. At the upper
endpoint, $c_1-\omega$ equals the follower's optimal investment
without the patent restriction.

Differentiating $G_L$ gives
\[
\frac{\partial G_L}{\partial c_1}
=\lambda\left[\Pi_1-(\Pi_1-\Pi_2)e^{\lambda\omega}\right]
e^{-\lambda c_1}-1.
\]
Whenever the logarithm is defined, the solution to the FOC is
\[
c^L(\omega)
=\frac1\lambda\ln\left(
\lambda\Pi_1-\lambda(\Pi_1-\Pi_2)e^{\lambda\omega}\right).
\]
The leader's best investment within the interval above is therefore
$\max\{c^B(\omega),c^L(\omega)\}$, or $c^B(\omega)$ if
$c^L$ is undefined. The upper endpoint $\frac1\lambda\ln(1+\lambda\Pi_2e^{\lambda\omega})$ does not constrain the leader's optimal choice
within this interval, because, whenever $c^L(\omega)$ is defined,
$c^L(\omega)\le \frac1\lambda\ln(\lambda\Pi_2)<\frac1\lambda\ln\!\left(1+\lambda\Pi_2e^{\lambda\omega}\right)$.
Since $c^L$ decreases in $\omega$ while $c^B$ increases in $\omega$,
the leader can switch from $c^L$ to $c^B$ at most once.

\paragraph{The switch from the no-patent investment.}
At $c_1=c_1(0)$, the follower can still choose its no-patent investment
as long as $\omega\le\omega_0$, where
\[
\omega_0
=c_1(0)-r_2(c_1(0),1)
=\frac1\lambda
\ln\frac{e^{\lambda c_1(0)}-1}{\lambda\Pi_2}>0.
\]
Next, we show that there is a unique switching width $\omega_1\in(0,\omega_0)$
at which the leader departs from the no-patent investment
to limit the follower's investment or deter its entry. We first show that for $0<\omega<\Pi_2/2$, the leader's best payoff from inducing
$c_2=c_1-\omega$ is strictly increasing in $\omega$.
When $c^L$ is optimal, the envelope theorem gives
\[
\frac{d}{d\omega}G_L(c^L(\omega),\omega)
=\lambda(\Pi_1-\Pi_2)e^{\lambda(\omega-c^L(\omega))}>0.
\]
At $c_1=c^B(\omega)$, the leader's payoff is
\[
G_L(c^B(\omega),\omega)
=\left[\Pi_2+
\frac{2\omega(\Pi_1-\Pi_2)}{\Pi_2}\right]
(1-e^{-\lambda c^B(\omega)})-c^B(\omega).
\]
Differentiation yields
\begin{align*}
\frac{d}{d\omega}G_L(c^B(\omega),\omega)
&=\frac{2(\Pi_1-\Pi_2)}{\Pi_2}
(1-e^{-\lambda c^B(\omega)})\\
&\quad+
\left[
\lambda\left(\Pi_2+
\frac{2\omega(\Pi_1-\Pi_2)}{\Pi_2}\right)
e^{-\lambda c^B(\omega)}-1
\right](c^B)'(\omega)>0.
\end{align*}
If the second term is non-negative, the derivative is positive.
Otherwise, $0<(c^B)'(\omega)<1$ and $\Pi_1>2\Pi_2$ imply that
the derivative exceeds
$1+(\lambda\Pi_2-2)e^{-\lambda c^B(\omega)}>0$,
where the last inequality follows from $\lambda\Pi_2>1$.

Define the optimal investment under full deterrence as
\[
c^D(\omega)
=\max\{\Pi_2-\omega,\min\{c^{FA},\omega\}\}.
\]
For $\omega\ge\Pi_2/2$, we also need to compare $c^D(\omega)$ with the no-patent
optimum, as shown later.
Its payoff increases until it reaches the full-appropriation maximum
and is constant thereafter.

The leader's best payoff from constraining the follower's
investment or deterring its entry altogether is continuous
in $\omega$. 
Its limit as $\omega\downarrow0$ is below $V_1(c_1(0))$,
while its value at $\omega_0$ is strictly higher than $V_1(c_1(0))$. If
$\omega_0<\Pi_2/2$, then $c_1(0)$ is the upper endpoint of the
interval for $c_1$, and a small reduction in $c_1$ from $c_1(0)$ raises $G_L$.
If $\omega_0\ge\Pi_2/2$, full deterrence gives a higher payoff
than retaining $c_1(0)$. Hence there is a unique switch
$\omega_1\in(0,\omega_0)$.

Next, we show that the investment to which the leader switches at $\omega_1$
is below $c^{FA}$. 
For the FOC solution, $c^L(\omega)<c^{FA}$ for every $\omega>0$.
For the boundary choice, $c^B(\omega)<c^{FA}$ when $\omega$
is small.
If $c^B$ reaches $c^{FA}$, substitution gives
\begin{align*}
&\lambda\left[G_L(c^{FA},\omega)-V_1(c_1(0))\right]\\
&\quad=
\left(\frac{\Pi_1}{\Pi_2}-1\right)
\left[
2\lambda\omega\left(1-\frac1{\lambda\Pi_1}\right)
-\frac{\Pi_1-\Pi_2}{\Pi_1}
\right]
+\ln\left(1+
\frac{\Pi_1/\Pi_2-1}{\lambda\Pi_1}\right)>0.
\end{align*}
Indeed, $c^B(\omega)=c^{FA}$ implies
$e^{\lambda\omega}-1
=2\omega(\lambda\Pi_1-1)/\Pi_2>2\lambda\omega$,
so $\lambda\omega>1$. Together with $\lambda\Pi_1>2$,
this makes the square bracket positive. The switch therefore occurs
before $c^B$ reaches $c^{FA}$. A switch on $c^D$ requires
$c^{FA}>\Pi_2/2$, as the preceding comparison shows.
Since $c^D$ then rises toward $c^{FA}$, whose payoff exceeds
$V_1(c_1(0))$, the switch occurs before $c^D$ reaches $c^{FA}$.
Thus the leader's investment jumps downward when $\omega$ passes $\omega_1$.

In addition, if the follower succeeds for sure by investing above the patent,
the leader earns at most the optimal accommodation payoff, which is
strictly below $V_1(c_1(0))$. If the patent does not restrict the
follower's investment below the patent, the leader earns at most
$V_1(c_1(0))$. For $\omega\leq\omega_1$, neither of these choices improves on
retaining $c_1(0)$. For $\omega>\omega_1$, the best payoff from
inducing $c_2=c_1-\omega$ or deterring entry altogether
strictly exceeds $V_1(c_1(0))$, so neither of these other
choices can be optimal.

\paragraph{Intermediate and broad protection.}
We now characterize the leader's investment for $\omega>\omega_1$. When $\omega>\omega_1$ and $\omega<\Pi_2/2$,
the leader chooses $c^L$ if it is well defined and $c^L>c^B$;
otherwise, it chooses $c^B$. As $\omega$ increases, $c^L$ decreases
and $c^B$ increases. At $\omega=\Pi_2/2$, $c^B(\omega)=\Pi_2/2$.

For $\omega\ge\Pi_2/2$, we first identify the best investment under
full deterrence and then compare it with choices that allow entry.
Full deterrence is feasible exactly when
\[
\max\{0,\Pi_2-\omega\}\le c_1\le\omega.
\]
Within this interval, the leader maximizes
$\Pi_1(1-e^{-\lambda c_1})-c_1$, so its optimal investment is
\[
c^D(\omega)
=\max\{\Pi_2-\omega,\min\{c^{FA},\omega\}\}.
\]
At $\omega=\Pi_2/2$, this choice equals $\Pi_2/2$ and $c^B$.

To rule out investments that induce $c_2=c_1-\omega$, note that
such entry requires $c_1>\omega$. At $c_1=\omega$,
\[
\left.\frac{\partial G_L}{\partial c_1}\right|_{c_1=\omega}
=\lambda\Pi_1e^{-\lambda\omega}
-\lambda(\Pi_1-\Pi_2)-1<0,
\]
because this derivative is less than
$2\lambda\Pi_2e^{-\lambda\Pi_2/2}-\lambda\Pi_2-1<0$.
The derivative remains negative throughout the interval where the
follower chooses $c_2=c_1-\omega$. Every such investment therefore
yields a lower payoff than the full-deterrence choice $c_1=\omega$,
whose payoff is no greater than that from $c^D(\omega)$.
Together with the earlier bounds on the other follower responses,
this leaves the payoff from $c^D(\omega)$ to compare with
$V_1(c_1(0))$. Thus, for $\omega\ge\Pi_2/2$, the leader retains
$c_1(0)$ if $\omega<\omega_1$ and chooses $c^D(\omega)$ if
$\omega>\omega_1$; at $\omega=\omega_1$, both choices are optimal.

We next determine whether, and for which patent widths,
the leader's investment exceeds the no-patent benchmark $c_1(0)$. Note that when $\omega$ is sufficiently large, $c^D=c^{FA}$.
As $\omega$ increases from $\Pi_2/2$, $c^D$ rises to $c^{FA}$ if $c^{FA}\ge\Pi_2/2$; otherwise it falls to $c^{FA}$ if $c^{FA}<\Pi_2/2$. In both cases, it remains at $c^{FA}$ once it reaches that level. From the preceding analysis, for $\omega<\Pi_2/2$, $c^L<c^{FA}$ if $c^L$ is well defined,  and $c^B<\Pi_2/2$. If $c^L$ is undefined, $G_L$ is strictly decreasing in $c_1$,
so its maximum over this interval is attained at $c^B$. For $\omega\ge\Pi_2/2$, $c^D$ lies between $c^{FA}$ and $\Pi_2/2$.
Hence investment after the switch never exceeds
$\max\{c^{FA},\Pi_2/2\}$. Since $c^{FA}<c_1(0)$, this bound
rules out investment above the no-patent level whenever
$c_1(0)\ge\Pi_2/2$.

If instead $c_1(0)<\Pi_2/2$, the leader switches at $\omega_1$
to an investment below $c^{FA}<c_1(0)$. The leader either chooses
$c^B(\omega)$ immediately or first chooses $c^L(\omega)$ and then
switches to $c^B(\omega)$. While $c^L(\omega)$ is chosen,
investment decreases with $\omega$ and remains below $c^{FA}$.
Once $c^B(\omega)$ is chosen, investment increases to $\Pi_2/2$
at $\omega=\Pi_2/2$. At $\omega=\Pi_2/2$, full deterrence becomes feasible and the leader
switches from $c^B(\omega)$ to $c^D(\omega)$, with
$c^B(\omega)=c^D(\omega)=\Pi_2/2$.
As $\omega$ increases further, $c^D(\omega)$ decreases to $c^{FA}$.
By monotonicity, $c^B(\omega)$ and $c^D(\omega)$ each cross $c_1(0)$ exactly once:
\[
c^B(\omega_2)=c_1(0),\qquad
\omega_1<\omega_2<\frac{\Pi_2}{2}
<\omega_3=\Pi_2-c_1(0).
\]
Hence investment exceeds the no-patent level exactly for
$\omega_2<\omega<\omega_3$. In both cases, sufficiently broad
patents yield $c_1(\omega)=c^{FA}$.

Finally, we verify that the follower enters after the leader's failure
for every patent breadth. No patent applies after failure, so entry
occurs exactly when
\[
c_1(\omega)<\Pi_1-\lambda^{-1}-c^{FA}.
\]
Since $c_1(\omega)\le\max\{c_1(0),\Pi_2/2\}$, it suffices to
show that this upper bound is below $\Pi_1-\frac1\lambda-c^{FA}$.
The maintained assumption gives
$c_1(0)<\Pi_1-\lambda^{-1}-c^{FA}$.
This already proves the claim if $\Pi_2/2\le c_1(0)$.
If $\Pi_2/2>c_1(0)$, then $c^{FA}<\Pi_2/2<\Pi_1/4$;
together with $\lambda\Pi_1>2$, this gives
\[
\Pi_1-\frac1\lambda-c^{FA}
>\frac{3\Pi_1}{4}-\frac1\lambda
>\frac{\Pi_1}{4}>\frac{\Pi_2}{2}.
\]
Thus the entry condition holds for every patent breadth, and the
follower chooses $c_1(\omega)+\Delta^{FA}$ after the leader's failure.
\end{proof}

\clearpage
\setcounter{section}{0}
\setcounter{subsection}{0}
\renewcommand{\thesection}{OA.\arabic{section}}
\renewcommand{\thesubsection}{\thesection.\arabic{subsection}}
\renewcommand{\theHsection}{OA.\arabic{section}}
\renewcommand{\theHsubsection}{\theHsection.\arabic{subsection}}
\pagenumbering{arabic}
\renewcommand{\thepage}{OA-\arabic{page}}
\begin{center}
{\LARGE\bfseries Online Appendix\par}
\end{center}

\section{Two-Firm Equilibrium at Smaller Monopoly Profits}\label{subsec:smallpi1}

For $1<\lambda\Pi_1\leq\kappa$, the piecewise payoff
$V_1(c_1)$ derived in the proof of
Proposition~\ref{prop:strategic-leader} still determines the
leader's equilibrium choice. Since the payoff is strictly concave
within each follower-response region, the possible positive optima
are the feasible stationary investments
\[
\frac{1}{\lambda}\ln(\lambda\Pi_2),
\qquad
\frac{1}{\lambda}
\ln\left(\lambda\Pi_1+\frac{\Pi_1}{\Pi_2}-1\right),
\qquad
\frac{1}{\lambda}\ln(\lambda\Pi_1),
\]
together with the full-deterrence boundary
\[
-\frac{1}{\lambda}\ln(1-\lambda\Pi_2)
\qquad\text{when }\lambda\Pi_2<1.
\]
Retain each stationary investment only when it is positive and
belongs to its corresponding follower-response region.
The imitation boundary cannot maximize the leader's payoff,
as established in the proof of Proposition~\ref{prop:strategic-leader}.
Comparing $V_1(c_1)$ across the remaining candidates and with
the exit payoff zero therefore determines the equilibrium.
If every positive candidate yields a nonpositive payoff,
the leader exits.

Unlike the case $\lambda\Pi_1>\kappa$, exit can occur when
$\Pi_2<1/\lambda$: accommodating competition is unprofitable,
while protecting monopoly can require an experiment that is
too costly. The leader then chooses zero despite the follower's
ability to benefit from a successful first experiment.
For $\Pi_2>1/\lambda$, accommodation yields a strictly positive
payoff, so exit cannot occur. At $\Pi_2=1/\lambda$,
the leader exits under the zero-profit convention.

\section{Proof of Lemma~\ref{lem:selection}}\label{subsec:onlinelemma}

\begin{proof}
We now show that the parameter choices required by the lemma exist
for every \(\Pi_1 > 1\). We give one construction for
\(1 < \Pi_1\leq3\) and another for \(\Pi_1\geq3\). In this proof,
baseline investments omit the superscript zero when no ambiguity arises.

We first derive payoff bounds that will establish the global comparisons
in conditions (i) and (ii). If \(c<\Pi_2\), profitable imitation is available after success,
so eventual duopoly is certain. The accommodation objective is
\[
(\Pi_2+\Pi^\ast)\bigl(1-e^{-(c-\underline c)}\bigr)-c.
\]
Its unconstrained investment is
\(\underline c+\ln(\Pi_2+\Pi^\ast)\), with payoff
\(\Pi_2+\Pi^\ast-1-\ln(\Pi_2+\Pi^\ast)-\underline c\).

Now suppose \(c\geq\Pi_2\) and a challenger enters after success. Its
investment \(r\) is interior, because imitation and the lower endpoint
cannot yield strictly positive profit. The follower's first-order
condition is
\[
e^{-r}=\frac{e^{-\underline c}-e^{-c}}{\Pi_2}.
\]
Permanent monopoly requires at least this challenger's failure. Therefore
\[
\bigl(1-e^{-(c-\underline c)}\bigr)\bigl[1-p(\underline c,c)\bigr]
\leq
\frac1{\Pi_2}
-\left(1+\frac1{\Pi_2}\right)e^{-(c-\underline c)}.
\]
It follows that the payoff from any such investment is bounded above by
\begin{equation}
\begin{split}
G(c;\underline c)
={}&\Pi_2+\Pi^\ast+\frac{\Pi_1-\Pi_2}{\Pi_2}-c\\
&-\left[\Pi_1+\Pi^\ast+\frac{\Pi_1-\Pi_2}{\Pi_2}\right]
e^{-(c-\underline c)}.
\end{split}
\label{eq:G}
\end{equation}
This is an upper bound for every number of post-success challenges.
When \(\Pi_2>1\), a useful coarser bound is
\begin{equation}
V(c;\underline c,\Pi^\ast)
\leq \Pi^\ast+\frac{\Pi_1-\Pi_2}{\Pi_2},
\qquad c\geq\Pi_2
\quad\text{with post-success entry}.
\label{eq:coarse}
\end{equation}
Here the base return is at most \(\Pi_2+\Pi^\ast\), the total cost is at
least \(\Pi_2\), and the probability of success with permanent monopoly
is at most \(1/\Pi_2\).

For \(\Pi_2>1\), full deterrence is infeasible if
\begin{equation}
\underline c<\Pi_2-1-\ln\Pi_2.
\label{eq:infeasible}
\end{equation}
Indeed, even without conditioning on a finite upper success frontier,
the next challenger would have a strictly positive optimal payoff.
Conditioning on success only increases its return.

We first verify the lemma for \(1 < \Pi_1\leq3\). Set
\begin{equation}
\Pi_2=\frac35\Pi_1,
\qquad
R(\Pi_2)=\frac{e^{\Pi_2-1/5}}{\Pi_2+4/5},
\qquad
\Pi^\ast_0=R(\Pi_2)-\Pi_2.
\label{eq:lowconstruction}
\end{equation}
Choose \(j=1\), \(r=\Pi_2-1/5\), and \(\delta=4/5\).
Since \(R=e^r/(1+r)\), these choices satisfy \eqref{eq:family}.

Thus \(R(\Pi_2)\) is the prize-inclusive duopoly return at the constructed
prize, and \(3/5\leq\Pi_2\leq9/5\). In this part, all payoffs without an
explicit prize argument are evaluated at \(\Pi^\ast_0\).

We begin with bounds that ensure a positive prize and locate the
fully deterring investment relative to the stationary points of the
competing payoff functions.
The function \(R\) is increasing and strictly convex, since
\[
R'=R\left(1-\frac1{\Pi_2+4/5}\right),
\qquad
R''=R\left[\left(1-\frac1{\Pi_2+4/5}\right)^2
+\frac1{(\Pi_2+4/5)^2}\right]>0.
\]
Its endpoint values satisfy
\[
\frac{53}{50}<R(3/5)<\frac{16}{15},
\qquad
R(9/5)<\frac{25}{13}<2.
\]
The tangent at \(8/5\), together with \(e^{7/5}>4\), gives
\[
R(\Pi_2)>
\frac{35}{36}\Pi_2+\frac19.
\]
In particular \(\Pi^\ast_0>11/180>0\).
This lower bound, convexity, and the endpoint upper bounds imply
\begin{equation}
R+\frac23\Pi_2
<
\frac54\left(\Pi_2+\frac45\right)
<
R+\frac23(\Pi_2+1).
\label{eq:sandwich}
\end{equation}

To establish condition (i), we show that accommodation is optimal for
the initial firm. Its proposed investment is
\[
c_1=\ln R=\Pi_2-\frac15-\ln(\Pi_2+4/5)\in(0,\Pi_2),
\]
with payoff \(R-1-\ln R>0\). The unconstrained maximum of the upper bound
\eqref{eq:G} for competing partial-entry choices is
\[
R+\frac23-1-\ln\left[R+\frac23(\Pi_2+1)\right].
\]
It is strictly below the accommodation payoff. To verify this, note
that \(\ln[(\Pi_2+1)/R(\Pi_2)]\) is concave, and
\((\Pi_2+1)/R(\Pi_2)>29/20\) at both endpoints. Hence
\[
\ln\left(1+\frac{2(\Pi_2+1)}{3R}\right)
>\ln\frac{59}{30}>\frac23.
\]

To complete this comparison, consider full deterrence. It is infeasible
when \(\Pi_2\geq1\). When \(\Pi_2<1\), we compare its best payoff with
the accommodation payoff. Its minimum investment is
\(-\ln(1-\Pi_2)\). Since
\[
\Pi_1+\Pi^\ast_0=R+\frac23\Pi_2
\leq\frac54+\frac23<\frac1{1-\Pi_2},
\]
its best payoff is
\((R+\tfrac23\Pi_2)\Pi_2+\ln(1-\Pi_2)\).
Convexity and \(R(1)<5/4\) give \(R\leq(19+11\Pi_2)/24\) on \([3/5,1]\).
Thus this payoff is bounded above by
\[
\frac{19}{24}\Pi_2+\frac98\Pi_2^2+\ln(1-\Pi_2)<0.
\]
The expression has negative value and derivative at \(3/5\), and its
second derivative is \(9/4-(1-\Pi_2)^{-2}<0\). This excludes full
deterrence as well as exit. The initial choice is therefore globally
optimal and strictly \(U\), because
\(R<\Pi_1+\Pi^\ast_0\).

We next establish condition (ii) by showing that the second firm
enters and fully deters subsequent entry. After the first failure, \eqref{eq:cD} applies with
\(r=\Pi_2-1/5\), giving
\[
c^D=\Pi_2-\frac15+\ln\frac54.
\]
The follower's FOC investment is interior and earns
zero. The second firm's payoff is
\[
V^D(\Pi_2)=
\frac{\Pi_2\,[R(\Pi_2)+2\Pi_2/3]}{\Pi_2+4/5}
-\Pi_2+\frac15-\ln\frac54.
\]
We first verify that this payoff is positive throughout the interval.
Define the polynomial
\[
P(t)=t^3-\frac{14}{5}t^2+\frac{26}{5}t-\frac{24}{5}.
\]
Direct differentiation gives
\[
(V^D)''=
\frac{R(\Pi_2)P(\Pi_2+4/5)+64/75}{(\Pi_2+4/5)^3}>0.
\]
Indeed \(P\) is increasing and exceeds \(-1/3\) on \([7/5,13/5]\), while
\(R<2\). Moreover
\[
(V^D)'(3/5)=\frac{26R(3/5)-27}{49}>0,
\qquad
V^D(3/5)>
\frac{3(53/50)}7-\frac8{35}-\frac9{40}
=\frac1{1400}>0.
\]

We next compare this investment with the second firm's other choices.
Accommodation yields
at most \(R-1-2\ln R<0\). By \eqref{eq:sandwich}, the upper bound
\eqref{eq:G} increases throughout the partial-entry interval up to
\(c^D\), and even its value there is below \(V^D\):
\[
V^D-G(c^D;c_1)
=(\Pi_1-\Pi_2)\frac{\Pi_2-1/5}{\Pi_2+4/5}>0.
\]
Also by \eqref{eq:sandwich}, the unconstrained full-appropriation
increment is below \(c^D-c_1\). The payoff is therefore decreasing among
fully deterring investments above \(c^D\). This proves that \(c^D\) is
the strict global optimum and is \(O\).

To verify condition (iii), we show that no further firm enters after
the second firm's failure, so \(m=0\). Using \eqref{eq:sandwich} and monotonicity of the entry cutoff,
\[
\begin{split}
c^D-\underline c_I(\Pi^\ast_0)
&>
-\frac{\Pi_2+4/5}{4}
+\ln(\Pi_2+4/5)+2\ln\frac54\\
&>\frac1{12}.
\end{split}
\]
The last inequality uses \(\Pi_2+4/5\leq13/5\),
\(\ln(7/5)>1/3\), and \(\ln(5/4)>1/5\).
Thus \(m=0\). Conditions (i) and (ii) follow from the strict payoff
comparisons and \eqref{eq:sandwich}; condition (iii) is immediate because
its left-hand side is positive.

To cover \(\Pi_1\geq3\), we allow the number of initial accommodating
firms to increase with \(\Pi_1\). We choose their prize-inclusive return
so that, after their failures, the next firm's best accommodation payoff
is exactly zero. The following sequence determines how many firms
accommodate.

For every integer \(j\geq1\), let \(\rho_j>1\) be the nontrivial root
\begin{equation}
\rho_j-1=(j+1)\ln\rho_j.
\label{eq:rho}
\end{equation}
The function \((t-1)/\ln t\) increases from one to infinity on \(t>1\).
Thus the sequence is increasing and unbounded, and \(\rho_j>j+1\). Also,
\[
\frac72<\rho_1<\frac{88}{25},
\qquad
6<\rho_2<\frac{27}{4},
\qquad
\ln\rho_j<j,\quad \rho_{j+1}<2\rho_j\quad(j\geq2).
\]
For the logarithmic bound, substitute \(e^j\) in \eqref{eq:rho} and use
\(e^j>j(j+1)+1\) for \(j\geq2\). For the doubling bound, substitution gives
\[
2\rho_j-1-(j+2)\ln(2\rho_j)
=j\ln\rho_j+1-(j+2)\ln2>0.
\]
The remaining fixed bounds are justified at the end of the proof.

We use this sequence to choose the profits and prize. Choose
\(j\geq1\) such that
\(\rho_j-1<\Pi_1\leq\rho_{j+1}-1\), and set
\begin{equation}
\delta=\frac{\sqrt{\Pi_1^2+4\rho_j}-\Pi_1}{2},
\qquad
\Pi_2=\rho_j-\delta,
\qquad
\Pi^\ast_0=\delta.
\label{eq:highconstruction}
\end{equation}
Set \(r=\rho_j-1\). Equation \eqref{eq:rho} gives
\(\exp[(r-\ln(1+r))/j]=\rho_j\), so this is another choice in
the common family \eqref{eq:family}.

Then \(0<\Pi_2<\Pi_1\), \(0<\delta<1\), and
\[
\Pi_2+\Pi^\ast_0=\rho_j,
\qquad
\Pi_1+\Pi^\ast_0=\frac{\rho_j}{\delta}.
\]
If \(j\geq2\), the doubling bound implies \(\delta>1/2\).
If \(j=1\), then \(\Pi_1\leq\rho_2-1<23/4\) and
\(\rho_1>7/2\) imply \(\delta>11/20\).

We first verify condition (i) for the proposed initial accommodation
choices. The first \(j\) investments are \(c_i=i\ln\rho_j\), \(i=1,\ldots,j\).
The last one is below \(\Pi_2\), because
\[
j\ln\rho_j=\rho_j-1-\ln\rho_j<\rho_j-\delta=\Pi_2.
\]
At the last of their decision frontiers,
\[
(j-1)\ln\rho_j-(\Pi_2-1-\ln\Pi_2)
=\delta+\ln\Pi_2-2\ln\rho_j<1-\ln\rho_j<0.
\]
Thus full deterrence is infeasible for every one of these firms.
The last firm's accommodation payoff is \(\ln\rho_j>0\); earlier
accommodation payoffs are larger.

We next compare accommodation with partial deterrence at each of these
\(j\) decisions. For \(j\geq2\), bound \eqref{eq:coarse} gives
\[
V_{\mathrm{partial}}
\leq\delta+\frac{\Pi_1-\Pi_2}{\Pi_2}
=\delta+\frac1\delta-1+\frac{1-\delta}{\rho_j-\delta}
<\frac85<\frac53<\ln\rho_j.
\]
This proves global optimality of all \(j\) accommodation choices.

For \(j=1\), we use bound \eqref{eq:G} to make the same comparison. Here
\(\Pi_2>5/2\), and
\[
\Pi_1+\Pi^\ast_0+\frac{\Pi_1-\Pi_2}{\Pi_2}<8<e^{\Pi_2}.
\]
Thus the largest value of \(G(c;0)\) on \(c\geq\Pi_2\) is at \(c=\Pi_2\).
Its positive terms satisfy
\[
\delta+\frac{\Pi_1-\Pi_2}{\Pi_2}
=\delta+\frac1\delta-1+\frac{1-\delta}{\rho_1-\delta}
<\frac{301}{220}+\frac9{59},
\]
whereas the subtracted exponential term is at least
\(\rho_1e^{1-\rho_1}>7/25\). Consequently
\[
G(c;0)\leq G(\Pi_2;0)
<\frac{301}{220}+\frac9{59}-\frac7{25}
<\frac54<\ln\rho_1.
\]
The rational gap to \(5/4\) is \(301/32450\). This proves the initial
accommodation choice globally optimal in this case as well.

Having verified the first \(j\) accommodation choices, we establish
condition (ii) for the next firm's fully deterring investment.
After the \(j\) failures, the frontier is
\(\underline c=j\ln\rho_j\). At \(\Pi^\ast_0\), let
\[
c^D_0=\rho_j-1-\ln\delta
=\underline c+\ln(\Pi_1+\Pi^\ast_0).
\]
A prospective challenger has the interior zero-profit investment
\(r=\rho_j-1\). Therefore \(c^D_0\) fully deters and attains the
full-appropriation upper bound. Its payoff is
\[
\frac{\rho_j}{\delta}-\rho_j+\ln\delta>0.
\]
By \eqref{eq:rho}, the next firm's best accommodation payoff is exactly
\[
\rho_j-1-(j+1)\ln\rho_j=0.
\]
Every partial-entry investment \(c\geq\Pi_2\), meanwhile, loses at least
\[
(\Pi_1-\Pi_2)\left(1-\frac1{\Pi_2}\right)>0
\]
relative to the full-appropriation upper bound, by \eqref{eq:G}.
Thus full deterrence strictly dominates accommodation and partial entry.
Together with
\(\Pi_1+\Pi^\ast_0=(1+r)/\delta\), these comparisons establish condition (ii).

It remains to verify condition (iii), which compares the fall in the
fully deterring investment with the increase in later firms' investments.
Here \(m\) is defined by
\eqref{eq:baselinecount}. At the selected parameters it is equivalent to
\begin{equation}
-\frac{j(1-\delta)}{(\rho_j-1)\delta}
+\frac{m\delta}{\rho_j}<0.
\label{eq:static-tail}
\end{equation}
Define the entry expression
\[
H(\delta)=
\rho_j\left(\frac1\delta-1\right)
-\ln\rho_j+2\ln\delta
=\underline c_I(\Pi^\ast_0)-c^D_0 .
\]
If \(m=0\), \eqref{eq:static-tail} is negative immediately.
If \(m\geq1\), then \(H(\delta)>0\).

When \(j=1\), we first show that at most one subsequent firm enters.
Indeed,
\[
\underline c_I(\Pi^\ast_0)-c^D_0
-\ln(\Pi_1+\Pi^\ast_0)
=
\frac{\rho_1}{\delta}-2\rho_1+1+3\ln\delta
\leq1-3\ln2<0.
\]
The expression decreases in \(\delta\) on \([1/2,1]\).
If \(m=1\), the condition \(H(\delta)>0\), together with
\(H(2/3)=1/2+2\ln(2/3)<0\), implies \(\delta<2/3\).
It follows that
\[
\rho_1(1-\delta)-(\rho_1-1)\delta^2
>\frac{4-\rho_1}{9}>0,
\]
which is precisely the sign required in \eqref{eq:static-tail}.

When \(j\geq2\), we use the count formula to bound the contribution
of later firms to the terminal derivative. For \(m\geq1\), it implies
\begin{equation}
\frac{m\delta}{\rho_j}
<
\frac{1-\delta+\delta\ln\delta/\rho_j}{\ln(\rho_j/\delta)}
<
\frac{1-\delta}{\ln(\rho_j/\delta)}.
\label{eq:countbound}
\end{equation}
It therefore suffices to show that participation implies
\begin{equation}
\Psi(\delta):=
j\ln(\rho_j/\delta)-(\rho_j-1)\delta>0.
\label{eq:signcondition}
\end{equation}
We therefore show that the participation condition \(H(\delta)>0\)
implies \eqref{eq:signcondition}. Both \(\Psi\) and \(H\) decrease
strictly on \((0,1)\).
Since \(\Psi(0^+)=+\infty\) and \(\Psi(1)=-\ln\rho_j<0\), let
\(\widehat\delta\) be the unique root of \(\Psi=0\). Its equation gives
\[
\ln\rho_j
=(\rho_j-1)(1-\widehat\delta)-j\ln\widehat\delta
>(\rho_j+j-1)(1-\widehat\delta).
\]
Consequently
\[
\frac{\rho_j(1-\widehat\delta)}{\widehat\delta}
<
\frac{\rho_j\ln\rho_j}{j(1+\ln\rho_j)}
<j+1.
\]
The second inequality follows from \(\ln\rho_j<j\), since
\[
\begin{split}
j(j+1)(1+\ln\rho_j)-\rho_j\ln\rho_j
={}&(j+1)\ln\rho_j\,(j-\ln\rho_j)\\
&+j(j+1)-\ln\rho_j>0.
\end{split}
\]
At this root,
\[
H(\widehat\delta)
=(1-\widehat\delta)
\left[1+\frac{\rho_j(1-\widehat\delta)}{\widehat\delta}\right]
+(j+2)\ln\widehat\delta<0.
\]
Thus \(H(\delta)>0\) requires \(\delta<\widehat\delta\), and hence
\(\Psi(\delta)>0\). Combining \eqref{eq:signcondition} and
\eqref{eq:countbound} gives \eqref{eq:static-tail}, proving condition (iii).

The remaining fixed signs follow from elementary series bounds.
We give the bounds here to complete the verification of both constructions.
For rational \(0<t<3\), write \(S_{20}(t)=\sum_{n=0}^{20}t^n/n!\).
Then
\[
S_{20}(t)<e^t<
S_{20}(t)+\frac{t^{21}}{21!}\frac1{1-t/22}.
\]
Substitution gives
\[
\begin{gathered}
\frac{371}{250}<e^{2/5}<\frac{112}{75},\qquad
e^{4/5}<\frac94,\qquad e^{7/5}>4,\qquad e^{8/5}<5,\\
e^{2/3}<\frac{59}{30},\qquad
e^{5/4}<\frac72,\qquad e^{63/50}>\frac{88}{25},\qquad
e^{63/25}<\frac{25}{2},\\
e^{23/12}>\frac{27}{4},\qquad e^{5/3}<6,\qquad
e^2>7,\qquad e^{5/2}>8.
\end{gathered}
\]
Also \(\ln(1+t)>t/(1+t)\), and
\[
\ln\frac54<\frac14-\frac1{32}+\frac1{192}
=\frac{43}{192}<\frac9{40},
\qquad
\ln\frac52>\frac{312}{343}>\frac{22}{25}.
\]
These inequalities establish the fixed signs used above.

Finally, we verify that the strict payoff comparisons persist under
small parameter changes. Every payoff margin was obtained from an explicit
continuous upper bound on the competing choices. For the bounded construction at \(\Pi_2=1\),
newly feasible initial full-deterrence choices from below have minimum
cost \(-\ln(1-\Pi_2)\to\infty\), so they remain unprofitable in a
bounded neighborhood. Thus the payoff certificates have the continuity
property stated in the lemma. The two analytic constructions together
prove the selection result for every \(\Pi_1\geq1\).
\end{proof}

\section{Numerical Illustration of the Innovation Reward}\label{subsec:numerical}

Fix $\lambda=1$, $\Pi_1=2.65$, and $\Pi_2=1.32$, and vary the
first-success prize over $0\leq\Pi^\ast\leq0.06$, as in
Figure~\ref{fig:innoreward}. The first successful firm retains
the prize if subsequent entry occurs; challengers receive no prize.
We verify both the continuous decline in terminal investment and
its downward jump.

We first identify the continuation following success. Let
$\underline c$ be the current failure frontier and $c$ the current
firm's investment. If $c<\Pi_2$, profitable imitation ensures eventual
duopoly. If $c\geq\Pi_2$, at most one challenger experiments after
success for these parameters.\footnote{At $\underline c=0$, substituting
the first challenger's FOC into the next challenger's payoff and
differentiating shows that the latter's optimized interior payoff is
bounded above by
\[
\max\left\{
\Pi_2-\ln(1+\Pi_2+\Pi_2^2),\
\Pi_2-1-2\ln\Pi_2
\right\}
=\max\{-0.08177,-0.23526\}<0.
\]
The endpoint payoffs are nonpositive as well. At a fixed success cost
$c$, raising the initial failure frontier raises the first
challenger's interior investment and weakly lowers the next
challenger's maximized payoff. The conclusion therefore holds for
every $\underline c\geq0$ at which the first challenger enters.}
When this challenger enters, its optimal investment and expected net
payoff are
\[
r(\underline c,c)
=\ln\left(\frac{\Pi_2}{e^{-\underline c}-e^{-c}}\right),
\qquad
W(\underline c,c)
=\frac{\Pi_2e^{-\underline c}}
       {e^{-\underline c}-e^{-c}}
 -1-r(\underline c,c).
\]
Let $c^D(\underline c)$ be the minimum investment $c\geq\Pi_2$
that makes $W(\underline c,c)\leq0$, with
$c^D(\underline c)=+\infty$ if none exists. The challenger exits at
zero profit. At the frontiers considered below, the current firm's
payoff is therefore
\[
V(c;\underline c,\Pi^\ast)=
\begin{cases}
(\Pi_2+\Pi^\ast)\bigl(1-e^{-(c-\underline c)}\bigr)-c,
& \underline c<c<\Pi_2,\\[0.8em]
\begin{aligned}
&\left(\Pi_1+\Pi^\ast+\frac{\Pi_1-\Pi_2}{\Pi_2}\right)
 \bigl(1-e^{-(c-\underline c)}\bigr)\\[-0.2em]
&\hspace{2em}{}-(\Pi_1-\Pi_2)-c,
\end{aligned}
& \Pi_2\leq c<c^D(\underline c),\\[0.8em]
(\Pi_1+\Pi^\ast)\bigl(1-e^{-(c-\underline c)}\bigr)-c,
& c\geq c^D(\underline c).
\end{cases}
\]

We next determine the first firm's choice. At $\underline c=0$,
$c^D(0)=+\infty$, because $W(0,c)$ decreases to
\[
\lim_{c\to\infty}W(0,c)
=\Pi_2-1-\ln\Pi_2
\simeq0.04237>0.
\]
The accommodation optimum is $c=\ln(\Pi_2+\Pi^\ast)$.
On the partial-entry piece, the unconstrained stationary investment
satisfies
\[
\ln\left(\Pi_1+\Pi^\ast+\frac{\Pi_1-\Pi_2}{\Pi_2}\right)
<\Pi_2
\qquad (0\leq\Pi^\ast\leq0.06).
\]
That piece is thus decreasing on $[\Pi_2,\infty)$ and is maximized at
$c=\Pi_2$. Both choices yield a positive payoff, so exit is dominated.
Their payoffs are
\[
\begin{aligned}
V\bigl(\ln(\Pi_2+\Pi^\ast);0,\Pi^\ast\bigr)
&=\Pi_2+\Pi^\ast-1-\ln(\Pi_2+\Pi^\ast),\\
V(\Pi_2;0,\Pi^\ast)
&=\left(\Pi_1+\Pi^\ast+\frac{\Pi_1-\Pi_2}{\Pi_2}\right)
  (1-e^{-\Pi_2})-\Pi_1.
\end{aligned}
\]
The second payoff minus the first has derivative
$1/(\Pi_2+\Pi^\ast)-e^{-\Pi_2}>0$, and changes sign once on the
plotted interval. Let $\widehat\Pi^\ast$ denote its unique zero:
\[
\widehat\Pi^\ast\simeq0.0245303488.
\]
Selecting the larger investment at a strictly positive payoff tie gives
\[
c_1^\ast(\Pi^\ast)=
\begin{cases}
\ln(\Pi_2+\Pi^\ast),&0\leq\Pi^\ast<\widehat\Pi^\ast,\\[0.3em]
\Pi_2,&\widehat\Pi^\ast\leq\Pi^\ast\leq0.06.
\end{cases}
\]
The first choice undershoots the full-appropriation level
$\ln(\Pi_1+\Pi^\ast)$; the second overshoots it and permits one risky
post-success challenge.

For $\Pi^\ast<\widehat\Pi^\ast$, failure of the first experiment
leaves $\underline c=\ln(\Pi_2+\Pi^\ast)$. We now verify that the
second firm optimally overshoots to deter entry after success.
Let $r(\Pi^\ast)$ denote the prospective challenger's investment
when its optimized payoff is zero. The FOC and zero-profit condition
give
\[
r(\Pi^\ast)-\ln\bigl[1+r(\Pi^\ast)\bigr]
=\ln(\Pi_2+\Pi^\ast),
\]
and the minimum fully deterring investment is
\[
c_2^\ast(\Pi^\ast)
=c^D\bigl(\ln(\Pi_2+\Pi^\ast)\bigr)
=r(\Pi^\ast)-\ln\bigl[1+r(\Pi^\ast)-\Pi_2\bigr].
\]
Over this prize interval,
\[
0.9406<r(\Pi^\ast)<0.9783,
\qquad
1.3964<c_2^\ast(\Pi^\ast)<1.4177,
\]
whereas
$\underline c+\ln(\Pi_1+\Pi^\ast)<1.2800$.
The full-appropriation payoff is therefore decreasing for
$c\geq c_2^\ast$, so $c_2^\ast$ is optimal among fully deterring
investments. Its net payoff exceeds $0.35$. Accommodation and partial
entry cannot do better: their unconstrained maximized payoffs are,
respectively,
\[
\begin{aligned}
&\Pi_2+\Pi^\ast-1-2\ln(\Pi_2+\Pi^\ast)<0,\\
&\Pi_2+\Pi^\ast+\frac{\Pi_1-\Pi_2}{\Pi_2}-1
 -\ln\left(\Pi_1+\Pi^\ast+\frac{\Pi_1-\Pi_2}{\Pi_2}\right)\\[-0.2em]
&\hspace{10em}{}-\ln(\Pi_2+\Pi^\ast)<0.
\end{aligned}
\]
These values bound every investment that permits entry after success,
including the payoff at $c=\Pi_2$ and the limit from below at
$c_2^\ast$. Thus $c_2^\ast$ is a strictly profitable global optimum.

This formula also explains the continuous decline before the switch.
Differentiating the zero-profit condition gives
\[
\frac{d r}{d\Pi^\ast}
=\frac{1+r}{r(\Pi_2+\Pi^\ast)}>0,
\qquad
\frac{d c_2^\ast}{d\Pi^\ast}
=\frac{r-\Pi_2}{1+r-\Pi_2}\,
  \frac{d r}{d\Pi^\ast}<0.
\]
Here $\Pi_2-1<r<\Pi_2$, and $r$ denotes $r(\Pi^\ast)$.
As the prize increases, the first firm's larger failed experiment
allows the second firm to deter entry after success at a lower
investment.

For $\Pi^\ast\geq\widehat\Pi^\ast$, the first firm instead invests
$\Pi_2=1.32$. In either case, experimentation stops after the last
investment described above fails. Indeed, at any failure frontier
$\underline c\geq\Pi_2$, even the full-appropriation upper bound is
negative:
\[
\Pi_1+\Pi^\ast-1-\ln(\Pi_1+\Pi^\ast)-\underline c
\leq 2.71-1-\ln(2.71)-1.32
\simeq-0.60695<0.
\]
The all-failure paths are consequently $U\to O\to E$ below the cutoff
and $O\to E$ at and above it. Terminal investment equals $c_2^\ast$
below the cutoff and $\Pi_2$ otherwise. It decreases smoothly before
the cutoff, jumps downward at it, and is constant afterward.
At the switch,
\[
\lim_{\Pi^\ast\uparrow\widehat\Pi^\ast}
c_{\mathrm{last}}(\Pi^\ast)
\simeq1.39641273,
\qquad
c_{\mathrm{last}}(\widehat\Pi^\ast)=1.32.
\]
The probability of eventual success, $1-e^{-c_{\mathrm{last}}}$,
falls from approximately $75.252\%$ to $73.286\%$, a decline of
about $1.97$ percentage points. The following values summarize
the two parts of the figure; $T$ counts attempts on the all-failure path.
\begin{center}
\small
\setlength{\tabcolsep}{7pt}
\renewcommand{\arraystretch}{1.15}
\begin{tabular}{cccccc}
\hline
$\Pi^\ast$ & $c_1^\ast$ &
\shortstack{Second attempt\\after failure} &
$T$ & $c_{\mathrm{last}}$ &
\shortstack{Probability of\\eventual success}\\
\hline
$0$     & $0.27763$ & $1.41763$ & $2$ & $1.41763$ & $75.77\%$\\
$0.024$ & $0.29565$ & $1.39683$ & $2$ & $1.39683$ & $75.26\%$\\
$0.025$ & $1.32000$ & Exit      & $1$ & $1.32000$ & $73.29\%$\\
\hline
\end{tabular}
\end{center}
\end{document}